\documentclass[aps,pra,reprint,longbibliography,nofootinbib,amsmath,amssymb]{revtex4-2}
\usepackage[T1]{fontenc}
\usepackage[utf8]{inputenc}
\usepackage{lmodern}
\usepackage{graphicx,booktabs,needspace,microtype}
\usepackage[hidelinks]{hyperref}
\usepackage{bookmark}
\newcommand{\Tr}{\operatorname{Tr}}
\newcommand{\kb}{k_{\rm B}}
\newcommand{\qo}{q_B}
\begin{document}

\title{Heat and irreversibility from quantum correlation dynamics}
\author{Kazushi Endo}
\author{Nobuhiko Yokoshi}
\email{n.yokoshi@omu.ac.jp}
\affiliation{Department of Physics and Electronics, Osaka Metropolitan University, Sakai, Osaka 599-8531, Japan}

\begin{abstract}
Light pulses can deposit the same heat yet carry different entropies. At fixed radiated energy and positive temperature, the pulse with higher entropy has less free energy. We trace both heat and optical entropy to two-time quantum correlations of the optical force. For a weakly coupled, damped vibration, we subtract the mean-force contribution from the probabilities of gaining and losing one quantum. The remaining terms enter the heat with opposite signs. Their sum sets the leading coefficient of the joint von Neumann entropy of all emitted light and, at positive temperature, of dimensionless entropy production. For a fixed source, the time-dependent mean cavity photon number and the leading heat at two receiver temperatures determine this coefficient. This requires vacuum optical inputs, a pure initial source state, a fixed pure final state, and no other record of emission. In collective Raman emission, reversing the pump detuning can turn heating into cooling while preserving the joint statistics of photon arrival times and channels in direct detection of the uncoupled source. For 3,000 to 10,000 atoms per pulse, regrouping the emitters changes the estimated entropy coefficient at fixed laser work, photon number, and leading heat when the preparation choice is recorded. Recording photon arrival times while modulating the cavity escape rate can bound this coefficient from below.
\end{abstract}
\maketitle

\section{Introduction}\label{sec:intro}

When light excites electrons in a solid, the forces they exert on the lattice change as the electrons relax~\cite{allen}. Two impulses separated by a vibrational period can reinforce each other. Half a period apart, they can cancel. A cooling curve averages over many modes with different periods, each of which can in turn change the electronic motion~\cite{phonon}. This averaging obscures the role of correlations between forces at different times in energy transfer.

A vibrating cavity mirror isolates energy transfer to a single mode. The intracavity field plays the role of the excited electrons and the mirror selects one vibrational frequency (Fig.~\ref{fig:1}(a))~\cite{opto,shot}. The motion of the mirror reveals the energy transferred to matter, while the escaping light gives access to the force correlations that drive the motion~\cite{noise}.

Fluctuations and response reveal dissipation~\cite{hara,saito}, and experiments have quantified entropy production in mechanical systems~\cite{brun,rossi}. Two-time correlations determine heat and work in open systems~\cite{kato,pseudo}. In measurements of finite-frequency current noise, the temperature of a resonant detector sets the relative weights of emission and absorption~\cite{lesovik}. Counting statistics can reveal entanglement~\cite{klich} and relate energy transfer to the flow of R\'enyi entropy into a thermal system~\cite{ans1,ans2}. When the output light of a coherently driven system is accessible, the second law also constrains its noise~\cite{schrauwen}. Correlations with the environment enter entropy production~\cite{espo,landi} and the accounting of heat and work~\cite{alipour}. In collective Raman emission, energy conservation relates laser work and atomic energy release to heat and radiation. Determining the optical free energy also requires the joint von Neumann entropy of all emitted light, including fluorescence. We show that energy exchange with a single vibration reveals the leading contribution to this entropy without resolving individual optical modes.

\section{Model and energy balance}\label{sec:model}

\begin{figure*}[t]
\centering
\includegraphics[hiresbb,width=.94\textwidth]{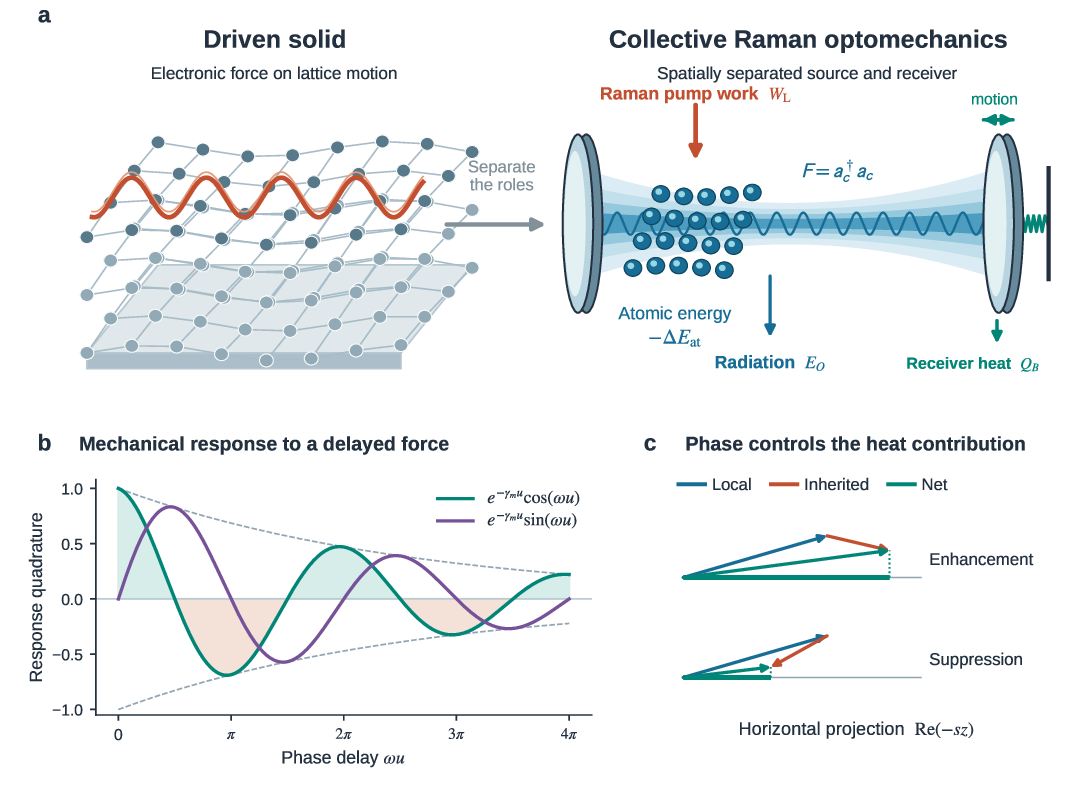}
\caption{Energy transfer from light to mechanical motion.
(a) Electronic forces drive lattice vibrations in a solid. In the cavity, light drives the mirror. Laser work $W_L$ and atomic energy $-\Delta E_{\rm at}$ supply radiation $E_O$ and heat $Q_B$. The schematic omits contact work.
(b) A delay $u$ in cavity lifetimes gives a phase lag $\omega u$ and attenuation $e^{-\gamma_m u}$. Here $\omega=\omega_m/\kappa$ and $\gamma_m=\Gamma_m/(2\kappa)$, with mechanical angular frequency $\omega_m$ and mechanical and cavity energy decay rates $\Gamma_m$ and $\kappa$. We use $\gamma_m/\omega=0.12$ to make damping visible.
(c) Earlier impulses can reinforce or oppose the current response. For the combined response $z$ and $s=\gamma_m+i\omega$, the horizontal projection $\Re(-sz)$ gives the signed contribution to energy loss. }
\label{fig:1}
\end{figure*}

An ensemble of $N$ three-level atoms releases a pulse into a cavity and free space (Fig.~\ref{fig:1}(a)). A shared radiation field can build coherence between emitters~\cite{dicke}. Unequal propagation delays can compete with the tendency of emitters to synchronize through this field~\cite{yokoshi}. In our model the field that couples the atoms also pushes on a mirror. The intracavity photon number $F=a_c^\dagger a_c$, with $a_c$ the cavity annihilation operator, sets the force.

The Raman process lets us vary the pulse at fixed laser work and atomic energy release. Our model draws on rubidium Raman laser experiments~\cite{bohnet,feedback} and the three-level theory of superradiant Raman scattering~\cite{yu}. Each atom starts in $|2\rangle$, the higher of two long-lived states. A classical pump of angular frequency $\omega_L$ couples it to the excited state $|3\rangle$. Emission into the cavity or free space takes the atom to $|1\rangle$. In converting a pump photon into an emitted photon, the atom thus releases the energy $\hbar\omega_{21}$ separating the two long-lived states.

Without repumping, complete transfer produces $N$ photons. The laser supplies net work $W_L=N\hbar\omega_L$ and the atoms release $-\Delta E_{\rm at}=N\hbar\omega_{21}$. Dividing the same atoms among several pulses leaves both contributions unchanged (Appendix~\ref{app:num}).

Let $B$ denote the receiver (the mirror and its thermal contacts) and $O$ all emitted light. After relaxation the total input energy satisfies $E_{\rm in}=W_L-\Delta E_{\rm at}+W_{\rm ctrl}=E_O+Q_B$. Here $W_{\rm ctrl}$ includes the work of switching the contacts~\cite{contact}, $Q_B$ is the mean increase in the bare energy of $B$ and $E_O$ is the radiation energy. We hold the laser work and atomic energy release fixed and compare the optical entropies of pulse trains that deliver the same mean heat.

We measure time in cavity lifetimes, $\tau=\kappa t_{\rm lab}$, where $\kappa$ is the cavity energy decay rate and $t_{\rm lab}$ is laboratory time. For a mirror of angular frequency $\omega_m$ and energy decay rate $\Gamma_m$, write $\omega=\omega_m/\kappa$ and $\gamma_m=\Gamma_m/(2\kappa)$. The single-photon coupling rate $g_0$ gives the dimensionless coupling $g=g_0/\kappa$. The thermal occupation $n$ at temperature $T$ fixes $\Theta=2n+1=\coth\!\big(\hbar\omega_m/(2\kb T)\big)$, with $\kb$ the Boltzmann constant.

Let $E_{ij}=\sum_{\ell=1}^N |i\rangle_\ell\langle j|$ denote collective atomic transitions, with the index $\ell$ labeling the atoms, and $b$ the mirror annihilation operator. The pump detuning $\Delta$ (positive above resonance), drive matrix element $\Omega$, atom--cavity coupling $G_{31}$, and fluorescence rate $\gamma$ are in units of $\kappa$. At two-photon resonance the rotating-frame Hamiltonian in units of $\hbar\kappa$ is
\begin{equation}\label{ham}
\begin{aligned}
 \mathcal H={}&-\Delta E_{33}+\Omega(E_{32}+E_{23})\\
 &+G_{31}(a_cE_{31}+a_c^\dagger E_{13})\\
 &+\omega b^\dagger b-gF(b+b^\dagger).
\end{aligned}
\end{equation}
The cavity and optical inputs start in vacuum and the mirror in equilibrium. We retain all three levels. The density operator $\rho$ evolves under the generator $\mathcal L\rho=-i[\mathcal H,\rho]+\sum_L\mathcal D_L\rho$, with $\mathcal D_L\rho=L\rho L^\dagger-\{L^\dagger L,\rho\}/2$ for each jump operator $L$~\cite{gks,lind}. Braces denote the anticommutator. The jumps are $a_c$, individual $\sqrt\gamma\,|1\rangle_\ell\langle3|$, $\sqrt{2\gamma_m(n+1)}\,b$, and $\sqrt{2\gamma_m n}\,b^\dagger$.

We use a cavity linewidth $\kappa/(2\pi)=11$~MHz and a mechanical decay rate $\Gamma_m/(2\pi)=10$~Hz. The optical parameters are $(\Delta,\Omega,G_{31},\gamma)=(2000,5,0.506,5.75)/11$. By default, collective pulses use $\omega_m/(2\pi)=20$~kHz and $T=1$~mK.

\section{Heat and irreversibility from quantum correlations}\label{sec:theory}

With linear coupling to a thermal vibration, the leading exchanges add or remove one quantum~\cite{side}. The interaction between mirror and resonant contacts conserves excitation number. Let $\Delta K$ be the change in their combined bare energy, in units of $\hbar\omega_m$, measured before the pulse and after relaxation~\cite{therm}. Gains and losses enter $\langle\Delta K\rangle$ with opposite signs and $\langle(\Delta K)^2\rangle$ with equal weight.

Even a prescribed force produces random energy changes in a thermal oscillator. To isolate the exchanges that contribute to optical entropy, we first consider the uncoupled output. It is pure for vacuum inputs, a pure initial source state, a fixed pure final state, and no other record of emission. As in perturbative calculations of entanglement~\cite{zanardi,pert}, the leading entropy comes from initially empty states. Only exchange amplitudes orthogonal to the uncoupled output populate these states.

At fixed $N$, let $d_+$ and $d_-$ be the probabilities of the receiver gaining and losing one quantum in this orthogonal component, divided by $g^2$ in the limit $g\to0$. Define $M_2=\lim_{g\to0}\langle(\Delta K)^2\rangle/g^2$ and let $D_0$ be the mean-force contribution to the scaled net exchange. The leading heat coefficient $q_B$ and the coefficient $c$ of the joint optical von Neumann entropy $S(O)$ in nats then satisfy
\begin{align}
 q_B&=\lim_{g\to0}\frac{Q_B}{\hbar\kappa g^2}=\omega(D_0+d_+-d_-),\label{heat}\\
 c&=\lim_{g\to0}\frac{S(O)}{g^2\ln(1/g^2)}=d_++d_-\notag\\
  &=M_2-\Theta D_0 .\label{entr}
\end{align}
The mean force contributes $(n+1)D_0$ and $nD_0$ to the scaled gain and loss probabilities, respectively. The logarithm comes from probabilities of order $g^2$ in initially empty optical states (Supplemental Material, Sec.~\ref{sm:continuum-entropy-at-weak-coupling}).

Since $d_\pm\ge0$, $c\ge |q_B/\omega-D_0|$. Even at $q_B=0$, $c\ge D_0>0$ for nonzero mean pressure and positive damping (Sec.~\ref{sm:the-energy-and-entropy-traces}).

\subsection{Inferring optical entropy from heat}
The mirror selects correlations over a range of delays (Fig.~\ref{fig:1}(b)). For scaled times $t>u\ge0$ the response is $K(t,u)=e^{-s(t-u)}$ with $s=\gamma_m+i\omega$. Write $F(t)$ for the Heisenberg photon number and $\langle\cdot\rangle_0$ for the expectation at $g=0$. Let $\mu(t)=\langle F(t)\rangle_0$, $C(t,u)=\langle\{F(t),F(u)\}\rangle_0/2$, and $\chi(t,u)=i\langle[F(t),F(u)]\rangle_0$ be the mean force, symmetrized correlation, and commutator response. The weighted contributions are
\begin{equation}\label{filter}
\begin{aligned}
 D_0&=2\Re\iint K\mu(t)\mu(u)\,du\,dt,\\
 U_0&=2\Re\iint KC\,du\,dt,\qquad
 A_0=\Im\iint K\chi\,du\,dt ,
\end{aligned}
\end{equation}
where each integral covers $0\le u<t<\infty$. Thus the mean pulse shape $\mu(t)$ alone fixes $D_0$.

The exchange coefficients $d_\pm=(\Theta\pm1)(U_0-D_0\pm A_0)/2$ separate the thermal weights from the optical dynamics (Sec.~\ref{sm:the-energy-and-entropy-traces}). As a result, $U_0$ and $A_0$ enter $q_B/\omega=U_0+\Theta A_0$ and $M_2=\Theta U_0+A_0$ with different weights. At fixed source, frequency and damping, two temperatures give the slope $\partial q_B/\partial\Theta=\omega A_0$. Eliminating $A_0$ gives
\begin{equation}\label{twot}
 c=\Theta\left(\frac{q_B}{\omega}-D_0\right)
   -\frac{\Theta^2-1}{\omega}\frac{\partial q_B}{\partial\Theta}.
\end{equation}

\begin{figure*}[t]
\centering
\includegraphics[hiresbb,width=.94\textwidth]{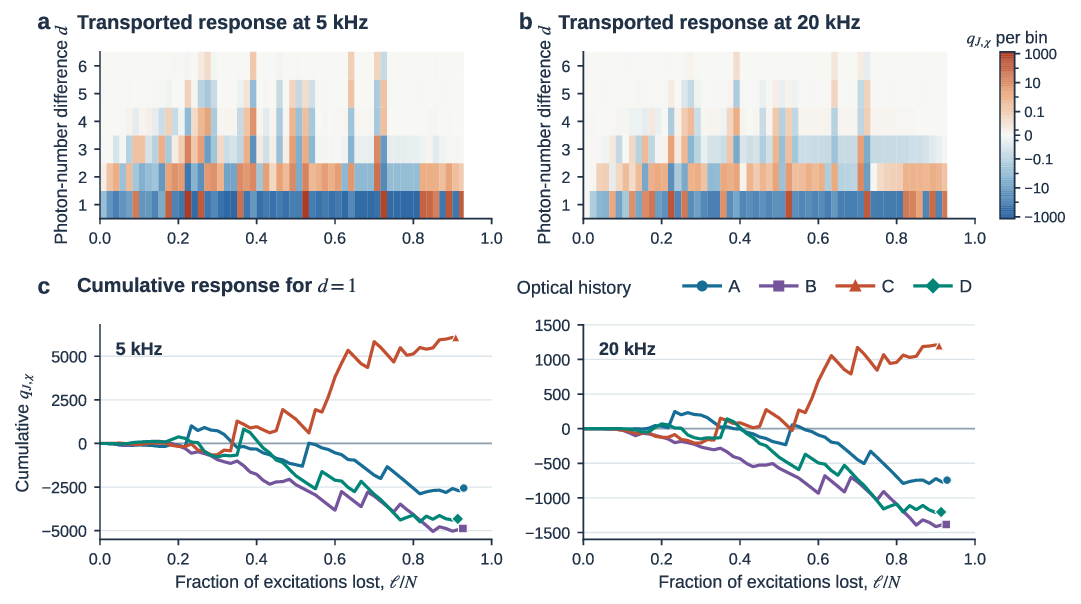}
\caption{Optical response across successive photon emissions.
(a) and (b) Colors show the part of the commutator contribution $q_{J,\chi}$ carried across at least one emission at 5 and 20~kHz, respectively. Both maps use history A (6,000 atoms, 1~mK) and a common symmetric logarithmic scale. The horizontal axis gives the fraction $\ell/N$ of photons emitted before the response began, in bins of up to 100 emissions. The vertical axis gives the photon-number difference $d$ between optical states. Blank regions begin where the force vanishes.
(c) For $d=1$, colors and end markers identify the four histories in both cumulative plots. The vertical scales differ.}
\label{fig:2}
\end{figure*}

\subsection{Irreversibility and the free energy of light}
At the receiver temperature $T>0$ the optical free energy is $F_O=E_O-\kb T S(O)$. Let $\tau_B$ and $\rho_B$ be the initial thermal state and the final state of the receiver. Let $I(O{:}B)$ denote the final mutual information and $D(\rho_B\Vert\tau_B)$ the relative entropy of the receiver with respect to equilibrium. Under the purity assumptions above, with the receiver initially independent of the source and optical inputs, unitary evolution gives~\cite{espo,reeb}
\begin{equation}\label{cost}
\begin{aligned}
 E_{\rm in}-F_O&=Q_B+\kb T S(O)\\
 &=\kb T\big(I(O{:}B)+D(\rho_B\Vert\tau_B)\big).
\end{aligned}
\end{equation}
The sum on the right is the dimensionless entropy production $(E_{\rm in}-F_O)/(\kb T)$. At fixed $N$ and $T>0$, $Q_B=O(g^2)$, so Eqs.~\eqref{entr} and~\eqref{cost} give
\[
 \lim_{g\to0}\frac{E_{\rm in}-F_O}{\kb T\,g^2\ln(1/g^2)}=c .
\]
This holds for both heating and cooling. At fixed heat and temperature, a larger $S(O)$ increases $E_{\rm in}-F_O$. If total input is also fixed, it lowers $F_O$ irrespective of the recovery protocol. Work extractable by a cyclic unitary also depends on the Hamiltonian and state spectrum (Sec.~\ref{sm:dependence-on-the-recovery-hamiltonian})~\cite{ergo,maj}.

\section{Dynamics of quantum correlations}\label{sec:dyn}

A photon can escape long before the mirror completes one oscillation. If the next photon arrives while the mirror is moving, its impulse can reinforce or oppose that motion. The outcome depends on correlations between the forces before and after emission (Fig.~\ref{fig:1}(b),(c)).

Let $X$ be the density operator of the atoms and cavity at $g=0$, evolving under the optical generator $\mathcal L_o$. A small mirror displacement drives a response proportional to $i[F,X]$. Its accumulated value $Y_\chi$ obeys
\begin{equation}\label{transport}
 \frac{dY_\chi}{d\tau}=(\mathcal L_o-s)Y_\chi+i[F,X],\qquad Y_\chi(0)=0 .
\end{equation}
Taking the trace with $F$ and integrating gives $A_0=\Im\int_0^\infty\Tr(FY_\chi(\tau))\,d\tau$ in Eq.~\eqref{filter}. An emission transfers both $X$ and $Y_\chi$ to the sector with one fewer excitation. The force after emission can therefore be correlated with a displacement that occurred before the photon escaped. The symmetrized correlation evolves with the same propagator and source $\{F,X\}/2$.

The difference in Eq.~\eqref{heat} and the sum in Eq.~\eqref{entr} both depend on the timing of emissions. Exchange amplitudes from different intervals add before their squared norm is taken. Their interference can reverse which pulse train has the larger entropy coefficient (Secs.~\ref{sm:interference-across-emissions} and \ref{sm:interference-between-emission-intervals}).

The net energy removed by mechanical damping comprises the bare heat $Q_B$ and an interaction-energy term $Q_i$. Figure~\ref{fig:2} traces the response contributing to their sum $Q_J$. Its leading coefficient is $q_J=q_B-w_c$, where $w_c$ represents contact work $-Q_i$ in units of $\hbar\kappa g^2$. We denote the commutator contribution to $q_J$ by $q_{J,\chi}$. Each numerical history follows optical sectors with waiting times integrated out. In panel (c) one history ends positive and three negative at both frequencies. These four histories cannot establish the ensemble sign. Contributions can also cancel within one interval (Fig.~\ref{fig:pairs}).

\subsection{Heat transfer within and across emission intervals}
Ignoring correlations across emissions can reverse the inferred effect of increasing the vibration frequency. For 3,000 atoms at 1 mK, increasing the frequency from 5 to 20 kHz raises the contribution to $q_J$ within emission intervals from 14 to 54. Yet the total falls from 69 to 24. In these 12 paired histories the contribution across intervals changes from $+55$ to $-30$, reversing the trend.

\begin{figure*}[t]
\centering
\includegraphics[hiresbb,width=.97\textwidth]{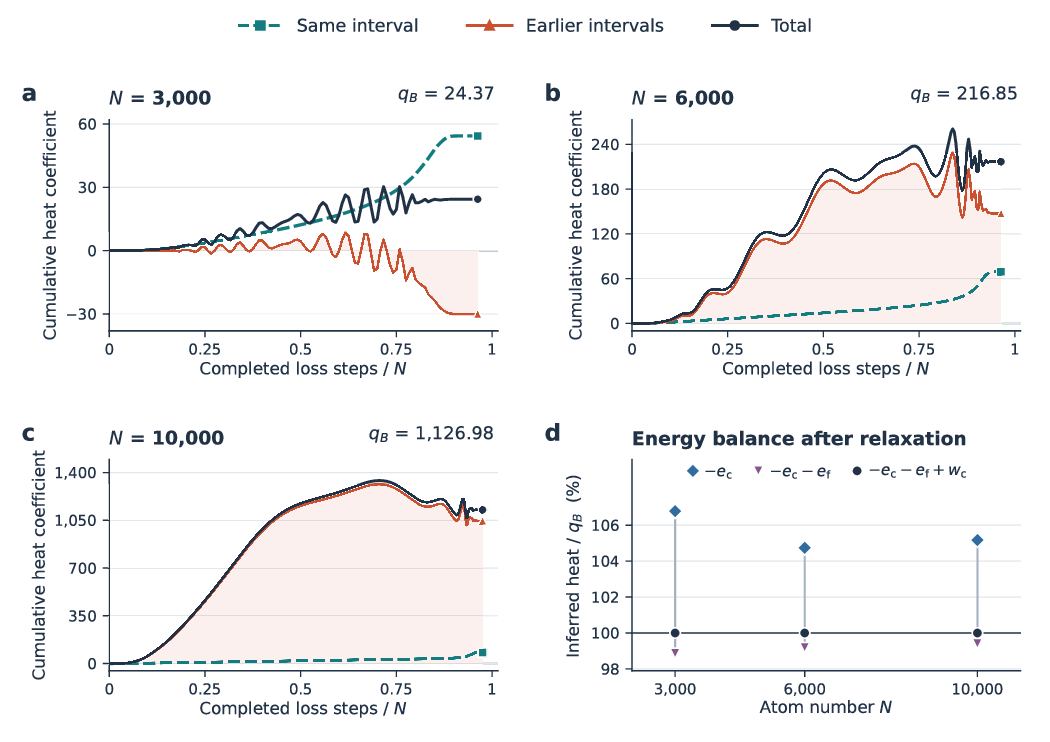}
\caption{Heat transfer during emission and energy balance after relaxation.
(a)--(c) At 20~kHz and 1~mK, the curves separate contributions to $q_B$ from forces acting within and across emission intervals. The total includes the mean force. Each curve accumulates contributions in order of photon loss until the force vanishes.
(d) The inferred heat is plotted relative to the receiver heat in the same compressed model. Diamonds use the cavity output energy shift $e_c$ alone, triangles include the fluorescence shift $e_f$, and circles also include contact work $w_c$. Shifts from zero coupling are in units of $\hbar\kappa g^2$ at leading order.}
\label{fig:3}
\end{figure*}

To isolate $q_B$ we sum over sectors labeled by the number of emitted photons. At 20 kHz, correlations across emissions oppose heating for 3,000 atoms. For 10,000 atoms they account for 93\% of the signed heat coefficient (Fig.~\ref{fig:3}(a)--(c)).

The light provides a second way to follow this energy. Each photon can leave with a slight frequency shift~\cite{emitter}, so we integrate the first spectral moment of each output relative to the common carrier. Let $e_c$ and $e_f$ be the leading changes from $g=0$ in cavity and fluorescence output energies, respectively, in units of $\hbar\kappa g^2$. Energy conservation requires $q_B=-e_c-e_f+w_c$. For 10,000 atoms, the cavity shift alone overestimates the heat by about 5\%. Fluorescence carries away part of the missing energy, while making thermal contact supplies a smaller amount. Together they reproduce the heat calculated from the mirror in the same compressed model (Fig.~\ref{fig:3}(d) and Sec.~\ref{sm:collective-emission-and-energy-balance}).

Once $D_0$ is known, the energy balance tests the difference $d_+-d_-$ in Eq.~\eqref{heat}. An equal increase in both exchange probabilities leaves that difference unchanged while increasing the entropy coefficient.

\section{Controlling irreversibility at fixed heat}\label{sec:trains}

\begin{figure*}[t]
\centering
\includegraphics[hiresbb,width=.96\textwidth]{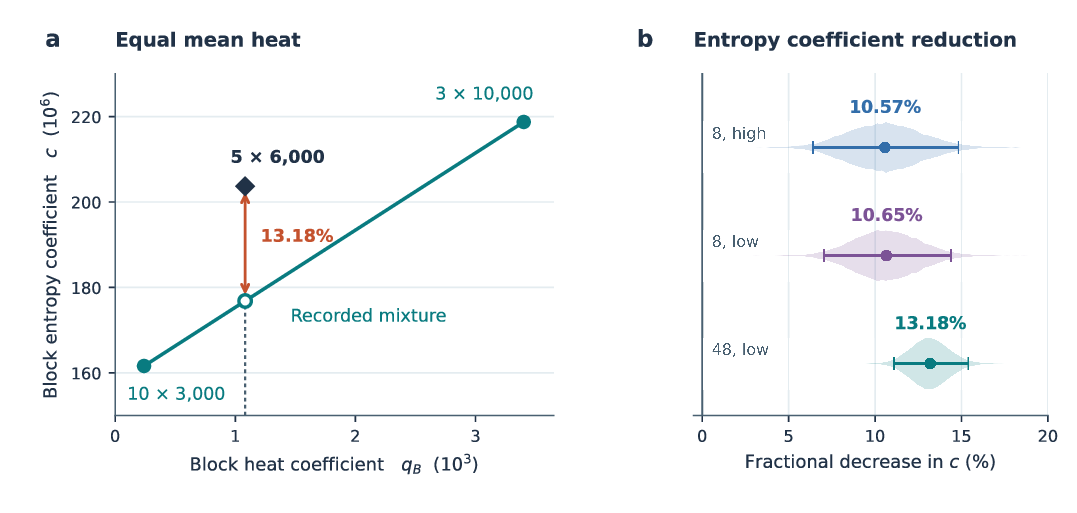}
\caption{Estimates of the entropy coefficient $c$ for pulse trains at equal mean heat.
(a) Each train emits 30,000 photons. The mixture (open circle) matches the reference heat coefficient (diamond). Their vertical separation gives $\delta c$ for 48 histories per atom number.
(b) Shading shows the distribution of the percentage decrease in $c$ over 32,768 resamples, each with heat rematched. Histograms are normalized to their peaks. Lines span the central 95\% (sampling variation only). The first two rows use the same eight histories per size at high and low occupation cutoffs. The third uses 48 other histories at the low cutoff.}
\label{fig:4}
\end{figure*}

Regrouping the atoms among pulses changes the timing of the force while preserving the laser work and atomic energy release. At finite coupling, Fig.~\ref{fig:small}(b) shows distinct entropies for each of five matched heats spanning cooling, exact balance, and heating. For large ensembles we compare the leading entropy coefficient $c$ at matched $q_B$ (Fig.~\ref{fig:4}).

Each train emits 30,000 photons including fluorescence. The reference uses five pulses of 6,000 atoms. The alternative uses three pulses of 10,000 atoms with probability $r$ and ten pulses of 3,000 otherwise. Each pulse starts with a fresh thermal receiver. We record the preparation choice $R$. The conditional entropy $S(O|R)$ averages the optical entropy over the known choices and excludes the randomness of preparation. For any quantity $X$, write $\delta X$ for the reference value minus the alternative average. Subscripts 3, 6, and 10 on pulse quantities give the atom number in thousands.

At 20 kHz and 1 mK, both trains heat the receiver. In the reference train, $d_+$ and $d_-$ differ by just 0.29\% of their sum. Regrouping reduces both. For 48 histories per size, matching the heat coefficient at $r\simeq0.266$ reduces $c$ by 13.2\% (central 95\% of resamples, 11.1--15.4\%). The leading entropy cost $\kb T S(O|R)$ falls by the same fraction. Because we do not match the control work, this percentage does not determine the change in $F_O$.

The mean cavity count $n_c$ also falls by 12.8\%, from 24,429 to 21,309. The decrease in $c/n_c$ is 0.47\% ($-0.41$ to $1.34$\%). These data alone cannot separate timing from the fraction of photons leaving through the cavity. In a separate calculation we change only the times at which the force reverses. At $g=0$, the count distribution and the instantaneous mean-square force are unchanged. Yet $c$ differs at numerically matched $q_B$, $D_0$ and leading control work (Sec.~\ref{sm:isolating-the-effect-of-timing}).

The response $A_0$ enters $q_B/\omega$ with weight $\Theta\simeq2{,}084$ but enters $c=\Theta(U_0-D_0)+A_0$ with unit weight. This makes the heat match particularly sensitive to $A_0$. We compared three estimates of $A_0$ and chose the one based on the time derivative of the force for its lower sampling variance (Appendix~\ref{app:num}). At the same $r$, the direct and projected trace estimates retain the 13.2\% decrease but miss the heat match. Refitting $r$ gives reductions of 3.9\% and 3.2\%. In these refits 24--27\% of resamples lack a physical match and 13--14\% reverse the ordering (Table~\ref{tab:3}). All estimates use truncated bases.

\section{Experimental signatures}\label{sec:expt}
\subsection{Temperature and detuning}

\begin{figure*}[t]
\centering
\includegraphics[hiresbb,width=.94\textwidth]{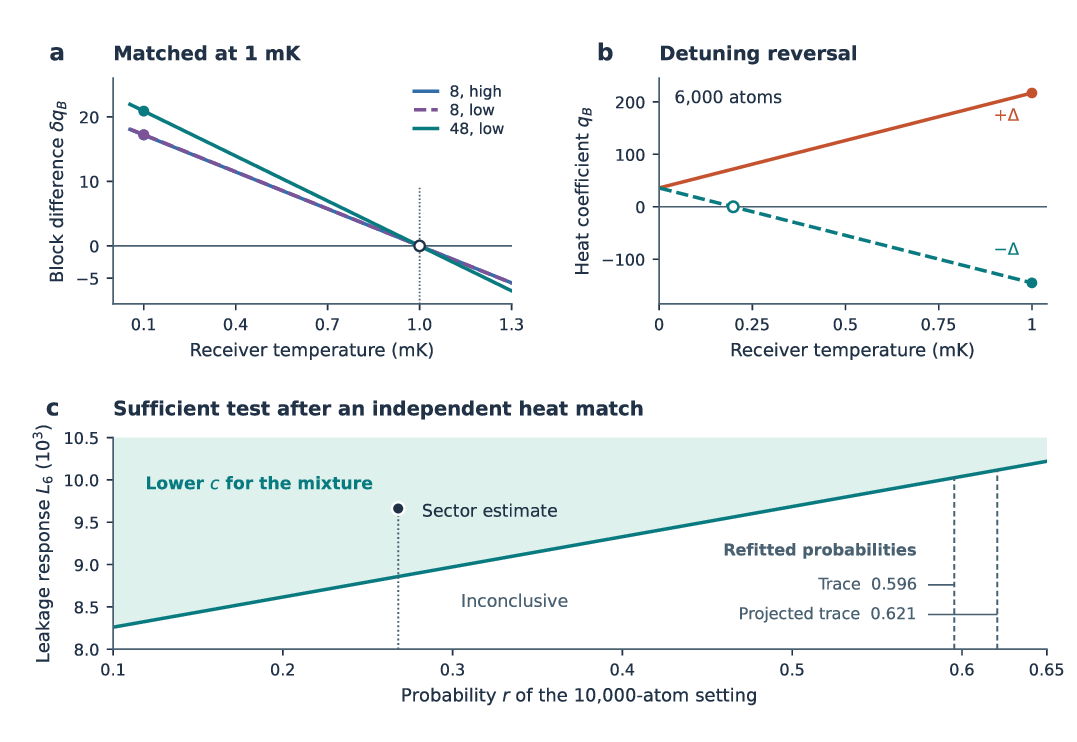}
\caption{Temperature dependence of heat transfer and an optical test of entropy ordering.
(a) The heat coefficient difference $\delta q_B$ (reference minus alternative) uses the mixing probabilities fitted at 1~mK in Fig.~\ref{fig:4}. Filled points mark 0.1~mK. The eight-history curves nearly coincide.
(b) For 6,000 atoms, the slope of $q_B$ versus temperature changes sign with the pump detuning.
(c) For 6,000 atoms, the leakage response is $L_6=U_{0,6}-H_{c,6}$. The count term $H_{c,6}$ is the sum of the second moment of the weighted count and the mean count, both measured without modulation (Appendix~\ref{app:opt}, Eq.~\eqref{inv}). Once equal heat is verified independently, a value of $L_6$ above the solid line implies a lower $c$ for the alternative train. The dot and line use Table~\ref{tab:5}. Dashed lines mark the two 48-history trace estimates of $r$ (Table~\ref{tab:3}).}
\label{fig:5}
\end{figure*}

For these trains, lowering the receiver temperature breaks the heat match. At fixed $r$, the same 48 histories per size give heat coefficients of 270 and 249 at 0.1 mK (Fig.~\ref{fig:5}(a)). Together with the match at 1 mK, $\delta q_B\simeq20.9$ at 0.1 mK and $\delta D_0\simeq-111$ from the mean pulse shapes recover $\delta c\simeq2.685\times10^7$ at 1 mK via Eq.~\eqref{twot}. This is the 13.2\% contrast in Fig.~\ref{fig:4}, calculated before rounding. The two trace refits select different mixtures, reducing the 0.1 mK heat contrast from 7.7\% to 1.3\% and 0.85\% (Table~\ref{tab:4}).

A second test reverses the pump detuning $\Delta$ at fixed atom number while maintaining two-photon resonance. With real couplings and fixed loss rates, the joint distribution of directly detected photon arrival times and output channels is invariant at $g=0$. The terms $D_0$ and $U_0$ stay fixed, but the commutator response $A_0$ reverses sign (Sec.~\ref{sm:why-passive-counts-do-not-suffice}).

For 6,000 atoms at 1 mK, the calculated heat coefficient switches from $+217$ to $-145$ (Fig.~\ref{fig:5}(b)). The half-sum isolates $\omega U_0$ and the half-difference, positive detuning first, isolates $\omega\Theta A_0$. At negative detuning, cooling replaces heating above 0.20 mK. The symmetry of direct counts need not survive spectral filtering or interference between temporal modes. At finite coupling even direct counts can change.

Resolving the heat directly is challenging. At 0.1 mK the primary difference in Fig.~\ref{fig:5}(a) corresponds to $1.15\times10^4g^2$ quanta. At $g=10^{-6}$ this is about $10^{-8}$ quanta against a thermal occupation of 104. The feasibility of resolving this difference by calorimetry in the weak-coupling regime remains uncertain.

\subsection{Probing energy exchange with light alone}
\begin{figure*}[t]
\centering
\includegraphics[hiresbb,width=.94\textwidth]{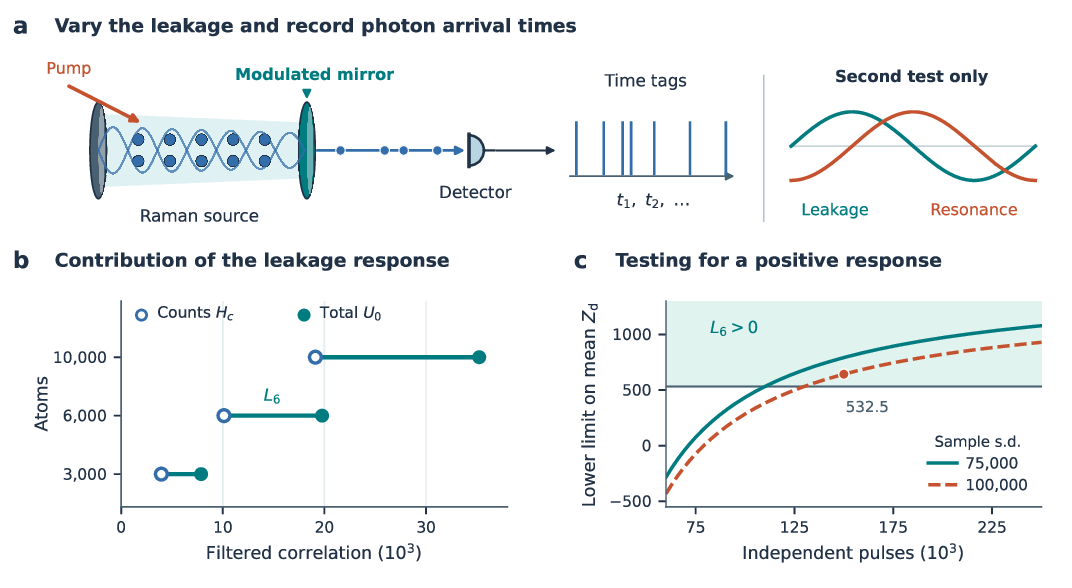}
\caption{Optical lower bound on the entropy coefficient of a single pulse.
(a) In the proposed setup, a detector records photon arrival times $t_j$ while changes in mirror transmission modulate the cavity escape rate. The second measurement also varies the cavity resonance.
(b) At 20~kHz, the count term $H_c$ and leakage response $L$ sum to $U_0$ (Table~\ref{tab:5}).
(c) The curves assume a sample mean of 1,700. A lower limit above 532.5 on the mean weighted count $Z_{\rm d}$ implies $L_6>0$ under the conditions of Sec.~\ref{sm:a-one-sided-test-through-the-modulated-port}. The dot assumes 150,000 pulses and a standard deviation of 100,000. Each point assumes a fixed sample size.}
\label{fig:6}
\end{figure*}

At $g=0$, varying the escape rate preserves the count symmetry under detuning reversal. Revealing the heat reversal in Fig.~\ref{fig:5}(b) requires access to $A_0$, for example by modulating the cavity resonance (Appendix~\ref{app:opt}). We combine input--output theory~\cite{input} and linear response~\cite{geier} with modulation of the optical coupling~\cite{sacher}. Varying the escape rate alone can bound $c$ for one pulse (Fig.~\ref{fig:6}(a)). Unmodulated photon times determine a count term $H_c$, and modulation gives the leakage response $L=U_0-H_c$ (Fig.~\ref{fig:5}(c)). For 6,000 atoms the sector sums in Fig.~\ref{fig:6}(b) give $H_c=10{,}113$ and $L_6=9{,}662$ (49\% of $U_0$).

The bound is $c_6\ge 2(\Theta-1/\Theta)L_6$ (Sec.~\ref{sm:bounding-the-entropy-from-one-leakage-response}). The proposed measurement modulates the escape rate by up to 0.8\% near 20~kHz. For each pulse, we sum the cosine of the modulation phase over all detection times. Multiplication by the prescribed weight $\pm3{,}300$ gives the raw statistic $Z_{\rm d}$. Varying only the monitored mirror redirects photons and biases the response downwards, giving a conservative test (Appendix~\ref{app:opt}).

For 150,000 independent pulses, a sample mean of 1,700 and a sample standard deviation of 100,000 for $Z_{\rm d}$ would give $L_6>440$ and $c_6>1.83\times10^6$ with 95\% confidence under the calibration assumptions of Sec.~\ref{sm:a-one-sided-test-through-the-modulated-port}. At one fresh sample per second~\cite{weiner}, this would take about 42 hours. Ordering the trains in Fig.~\ref{fig:4} requires a stronger test. The sector sums give a separate heat match at $r\simeq0.268$. There the sufficient condition in Fig.~\ref{fig:5}(c) requires $L_6$ above about 8,858 with the other count terms fixed.

\section{Discussion}\label{sec:disc}

The timing of optical forces shapes the partition of laser work and atomic energy between radiation and heat. After subtraction of the mean-force contribution, energy transfers in opposite directions can cancel in the net heat yet add to the optical entropy. At positive temperature, even a pulse that deposits no net heat can leave less optical free energy than the energy supplied.

For two pulses with equal $q_B$ and $D_0$ at a positive temperature, Eq.~\eqref{twot} gives a direct test. As the receiver temperature alone is varied, the pulse with the larger entropy coefficient at the match has the larger heat coefficient below that temperature and the smaller one above it.

In solids, varying pulse duration at fixed absorbed energy could probe fluctuations in energy transfer to a lattice mode. Other modes may retain information. In our model, an unobserved environment can record the first emission time and increase optical entropy without changing the heat, photon counts or their responses (Sec.~\ref{sm:an-undetected-record-of-the-first-emission}).

\begin{acknowledgments}
This work was supported by the Japan Society for the Promotion of Science (JSPS) KAKENHI grants JP22K04863, JP22H05131 and JP22H05132 and by the JSPS International Joint Research Program (JRP-LEAD with UKRI) under grant JPJSJRP20241710.
\end{acknowledgments}

\appendix
\section{Energy balance and numerical methods}\label{app:num}

Only the pump changes the population $E_{22}$. Its laboratory-frame Hamiltonian is
\[
 H_L=\hbar\kappa\Omega(e^{-i\omega_L t_{\rm lab}}E_{32}+e^{i\omega_L t_{\rm lab}}E_{23}).
\]
The mean power $\langle\partial_{t_{\rm lab}}H_L\rangle$ equals $-\hbar\omega_L\,d\langle E_{22}\rangle/dt_{\rm lab}$. Switching the drive at the endpoints costs zero mean work. In Eq.~\eqref{ham} the atom--cavity coupling conserves $F+E_{22}+E_{33}$. Each optical emission lowers this sum by one. Transmitted pump light does no work. We exclude preparation, detection and reset costs.

During the pulse, the mirror stores excess energy $E_m=\hbar\omega_m(\langle b^\dagger b\rangle-n)$. Its endpoints vanish and
\begin{equation}\label{storage}
\begin{aligned}
 \frac{dE_m}{d\tau}&=2g\hbar\omega_m\Im\langle Fb\rangle-2\gamma_m E_m,\\
 Q_B&=\int_0^\infty 2\gamma_m E_m\,d\tau .
\end{aligned}
\end{equation}

For each optical channel we use the first spectral moment relative to $\omega_L+\omega_{21}$, integrated symmetrically in the Markov model (Sec.~\ref{sm:optical-moments-and-control-work}). Subtracting the common carrier analytically leaves the shift from $g=0$ through second order. For the emission operator $P=a_c^\dagger E_{13}$ the adjoint $\mathcal L_o^\dagger$ of the generator in Eq.~\eqref{transport} gives $\dot F=iG_{31}(P^\dagger-P)-F$. Thus $\dot\mu=2G_{31}\Im\langle P\rangle_0-\mu$, whereas $\partial_t\chi(t,u)|_{t=u^+}=-2G_{31}\Re\langle P(u)\rangle_0$. The complex response $Z=\iint K(iC+\Theta\chi/2)\,du\,dt$ gives $q_B=2\omega\Im Z$, $q_J=-2\Re(sZ)$ and $w_c=2\gamma_m\Re Z$.

We exploit permutation symmetry while keeping the individual fluorescence channels~\cite{bastin}. Figures~\ref{fig:2} and~\ref{fig:pairs} share four 6,000-atom histories. In Fig.~\ref{fig:3} we compress the state at each loss count. The balance residual below $8\times10^{-8}$ tests internal consistency. In Fig.~\ref{fig:4} we estimate $D_0$ from distinct pairs of histories. Our primary estimate of $A_0$ in Fig.~\ref{fig:4} uses integration by parts with $\mathcal L_o^\dagger F$ (Secs.~\ref{sm:collective-emission-and-energy-balance} and \ref{sm:comparing-pulse-trains}).

\section{Thermal and optical measurements}\label{app:opt}

\subsection{Inferring the entropy coefficient from heat}
Measure the excess heat during emission and relaxation relative to a pump-off reference. Subtract the thermal occupation of the mirror from the measured value, then integrate as in Eq.~\eqref{storage}. Extract the $g^2$ coefficient by varying $g$ at fixed source or bounding higher orders. Calibrate $g,\kappa,\omega_m,\Gamma_m,T$ independently. For temperatures $T_1>T_2>0$, the derivative in Eq.~\eqref{twot} is $(q_B(T_1)-q_B(T_2))/(\Theta_1-\Theta_2)$ with $\Theta_i=\Theta(T_i)$. Infer $D_0$ from the mean cavity flux using Eq.~\eqref{filter}. For a recorded mixture, obtain $D_0$ for each pulse type before averaging over the choices.

For the pulse trains in Fig.~\ref{fig:4}, pilot measurements of the heat coefficients at $T_1$ set the mixing probability
\[
 r=\frac{5q_{B,6}-10q_{B,3}}{3q_{B,10}-10q_{B,3}} .
\]
This requires a nonzero denominator and $0\le r\le1$. Verify the match on fresh pulses. Test the sign of $\delta c$ over the full interval of admissible $r$, including any measured mismatch (Secs.~\ref{sm:cooling-with-an-imperfect-heat-match} and \ref{sm:uncertainty-and-source-stability}).

\subsection{Optical measurement}
For the uncoupled source, let $C_f=\sum_j f(t_j)$ sum a weight $f$ over all cavity photon emission times $t_j$. Apply a waveform $v$ of amplitude $\epsilon$ to the leakage rate or the resonance. Define $R_\kappa(f,v)$ and $R_\delta(f,v)$ as the derivatives of the mean of $C_f$ at $\epsilon=0$ under the respective changes $1\to1+\epsilon v$ and $\mathcal H\to\mathcal H-\epsilon vF$. Include the immediate intensity change and extend bilinearly from real to complex waveforms. At fixed incomplete detection efficiency, correct the count moments for independent losses (Sec.~\ref{sm:why-passive-counts-do-not-suffice}).

Use $H(t)=e^{-i\phi(t)}$, where the phase $\phi(t)$ has a uniform initial value on $[0,2\pi)$ and independent Gaussian increments of mean $\omega\,dt$ and variance $2\gamma_m\,dt$, so $\langle H(t)\bar H(u)\rangle=K$ for $t>u$. Here the bar denotes conjugation. Averaging over waveforms and repetitions with mean cavity count $n_c=\int\mu(t)\,dt$, we obtain
\begin{equation}\label{inv}
\begin{aligned}
 H_c&=\langle |C_H|^2\rangle+n_c,\\
 U_0&=H_c-2\Re\langle R_\kappa(H,\bar H)\rangle,\\
 A_0&=\Im\langle R_\delta(H,\bar H)\rangle .
\end{aligned}
\end{equation}
Averaging over the initial phase in Eq.~\eqref{inv} gives $A_0=2\langle R_\delta(\cos\phi,\sin\phi)\rangle$. It suffices to modulate the resonance with $\sin\phi$ and weight arrivals with $\cos\phi$ (Secs.~\ref{sm:the-count-term-and-the-two-optical-derivatives}--\ref{sm:why-passive-counts-do-not-suffice}).

The $n_c$ term accounts for jumps (Secs.~\ref{sm:the-count-term-and-the-two-optical-derivatives} and \ref{sm:heat-and-the-centered-two-mode-matrix}). For independent repetitions with the same waveform, $D_0=\langle C_H^{(1)}\overline{C_H^{(2)}}\rangle$. At positive temperature the inequalities $d_\pm\ge0$ imply $|A_0|\le U_0-D_0$. At 20~kHz and 1~mK, omitting $A_0$ from $c$ or $M_2$ costs at most $1/(\Theta-1)<0.049\%$ in relative error for positive coefficients. This bound excludes counting and calibration errors and does not apply to the mean heat.

For the trains in Fig.~\ref{fig:4}, a sufficient condition for $\delta c>0$ is
\begin{equation}\label{criterion}
 5(1-\Theta^{-2})L_6 > 10(1-r)H_{c,3}+3r H_{c,10}.
\end{equation}
In Eq.~\eqref{criterion} compare the lower limit on the left with the upper limit on the right (Sec.~\ref{sm:bounding-the-entropy-from-one-leakage-response}). The sector inputs make this test inconclusive above $r\simeq0.494$, including both trace refits.

\subsection{Calibrating the optical response}
The real waveform $v=\cos\phi$ gives $L=-4\langle R_\kappa(v,v)\rangle$. Sample six signed changes in escape rate to estimate the slope. Figure~\ref{fig:6}(c) uses raw counts without a collection correction. The randomized modulation sets the sign of the weight in $Z_{\rm d}$ (Sec.~\ref{sm:leakage-modulation-with-6000-atoms}). We require the monitored port to carry at least half the linewidth, a baseline detection probability up to 0.25 and a residual gain modulation of up to 0.1\% proportional to the applied waveform. These bounds and the remaining bias allowance need independent checks (Sec.~\ref{sm:a-one-sided-test-through-the-modulated-port}).

\subsection{A second optical measurement}
In an independent run with modulation amplitude $u$, choose $\sigma=\pm1$ with probabilities $(1\pm1/\Theta)/2$. Add $-uF\cos\phi$ to $\mathcal H$ and set the relative leakage rate to $\lambda(t)=1+2\sigma u\sin\phi(t)$. For independent detection at constant efficiency $\eta$, form
\begin{equation}\label{jointprod}
 G(u)=\frac{1}{u^2}\left\{\left\langle
 \prod_{j\ {\rm detected}}\left(1+\frac{\lambda(t_j)^{-1}-1}{\eta}\right)
 \right\rangle-1\right\}.
\end{equation}
Include empty records. The product compensates for the change in jump probability. Averaging over the initial phase gives $(4G(u)-G(2u))/3\le M_2/\Theta\le G(u)$ at full bandwidth for $0<u<1/4$ (Sec.~\ref{sm:two-controls-at-finite-modulation}). At $u=0.0002$ the resonance and linewidth excursions are 2.2 and 4.4 kHz. Double both in the second acquisition. Randomizing the sinusoidal frequency reproduces the two-time kernel (Sec.~\ref{sm:leakage-modulation-with-6000-atoms}).

Compare the estimates of $M_2$ in separate runs at $g=0$. Varying collection can bias both equally (Fig.~\ref{fig:portbias}), so fix or calibrate it independently. Agreement cannot exclude an environment that records emission times. Two-copy interference can test for such a record in small systems (Secs.~\ref{sm:an-undetected-record-of-the-first-emission} and \ref{sm:two-copy-purity-measurement-for-few-atoms}). The joint test is more demanding than the sign test in Fig.~\ref{fig:6}(c). One design assumes 18.1 million pulses, 80\% detection efficiency and control of the mean products to 4 and 16 parts per million (Secs.~\ref{sm:two-controls-at-finite-modulation} and \ref{sm:confidence-limits-for-prospective-measurements}).

One rubidium cavity directed 92\% of photons through one mirror with 41\% detection thereafter~\cite{specht}. Strontium pulses gave 6\% effective heterodyne efficiency~\cite{norcia}. Neither establishes time-tagging efficiency here. Detectors reached about 80\% at low continuous flux~\cite{yama}. At 20\% collection, sampled intervals for 6,000 atoms imply 2.7--4.8 million counts per second. Test dead time across the burst. Reusing atoms speeds readout but can reduce successive signals~\cite{bohr}. Verify reset and independence or analyze independent loading cycles.

\makeatletter
\let\auto@bib@innerbib\@empty
\makeatother


\onecolumngrid
\clearpage
\pdfbookmark[0]{Supplemental Material}{supplement}
\setcounter{equation}{0}
\setcounter{figure}{0}
\setcounter{table}{0}
\renewcommand{\theequation}{S\arabic{equation}}
\renewcommand{\thefigure}{S\arabic{figure}}
\renewcommand{\thetable}{S\arabic{table}}
\renewcommand{\theHequation}{supp.\arabic{equation}}
\renewcommand{\theHfigure}{supp.\arabic{figure}}
\renewcommand{\theHtable}{supp.\arabic{table}}
\newcounter{suppsec}
\newcounter{suppsub}[suppsec]
\renewcommand{\thesuppsec}{S\arabic{suppsec}}
\renewcommand{\thesuppsub}{\thesuppsec.\arabic{suppsub}}
\providecommand{\theHsuppsec}{\arabic{suppsec}}
\providecommand{\theHsuppsub}{\arabic{suppsec}.\arabic{suppsub}}
\newcommand{\Ssection}[1]{\par\Needspace{7\baselineskip}\bigskip
 \refstepcounter{suppsec}\pdfbookmark[1]{\thesuppsec. #1}{ssec.\thesuppsec}%
 \noindent{\large\bfseries\thesuppsec.\quad #1\par}\nobreak\smallskip}
\newcommand{\Ssubsection}[1]{\par\Needspace{5\baselineskip}\medskip
 \refstepcounter{suppsub}\noindent{\bfseries\thesuppsub.\quad #1\par}\nobreak\smallskip}
\newcommand{\Stablecaption}[1]{\refstepcounter{table}%
 \par\noindent{\small TABLE~\thetable. #1\par}\smallskip}
\begin{center}
{\large\bfseries Supplemental Material\par}
\end{center}

\Ssection{Recovering force correlations from the cavity output}\label{sm:recovering-force-correlations-from-the-cavity-output}

\Ssubsection{Energy and the two thermal fields}\label{sm:energy-and-the-two-thermal-fields}
To connect the cavity output to both moments of energy exchange, we first express the receiver energy in terms of two fields. Write $d=a_c$ and $t=\tau$. At constant coupling, integrating Eq.~\eqref{storage} through relaxation gives
\begin{equation}
 q=\frac{Q_B}{\hbar\kappa g^2}=\frac{2\omega}{g}\int_0^\infty\Im\langle Fb\rangle\,dt .
 \label{eq:opt-bare}
\end{equation}
Purify the oscillator and each incident thermal mode with an inert copy. For each physical mode let $b_+$ and $b_-$ annihilate the two auxiliary vacuum modes. The physical annihilator is $\sqrt{n+1}\,b_++\sqrt n\,b_-^\dagger$. Exchanging $+$ and $-$ gives the copy annihilator. Subtracting the copy number gives $b_+^\dagger b_+-b_-^\dagger b_-$. For finitely many resonant, number-conserving contacts, the copy retains the incident energy. The final mean difference summed over modes is therefore $Q_B/(\hbar\kappa\omega)$. Complete emission leaves the source in a fixed pure state. The final ket $\Psi$ thus gives identical nonzero spectra for the purified receiver and all light, including fluorescence.

Inner products are linear in the second argument. In the Markov limit~\cite{lind,input,Hudson} a unit impulse at $t$ gives normalized output modes
\[
 h_\pm(t;r)=\sqrt{2\gamma_m}\,\mathbf 1_{r\ge t}\,e^{-(\gamma_m\pm i\omega)(r-t)},\qquad
 \langle h_\pm(t),h_\pm(u)\rangle=e^{-\gamma_m|t-u|\mp i\omega(t-u)}.
\]
Here $r$ is the output time and $\mathbf 1$ is the indicator function. Set $w_+=n+1$, $w_-=n$, $\alpha=g\sqrt\Theta$ and $h_t=(\sqrt{w_+}h_+(t)\oplus\sqrt{w_-}h_-(t))/\sqrt\Theta$. Let $V_t$ be $\Psi$ with $F$ inserted at $t$, retaining $g$ throughout, and set $W_v=\int_0^\infty v(t)V_t\,dt$ for a waveform $v$. Let $\boldsymbol a_\pm$ collect the annihilation operators in each auxiliary output branch and set $\boldsymbol a=\boldsymbol a_+\oplus\boldsymbol a_-$. These operators commute with optical jumps and kill the incident vacuum. Commuting them through the interaction gives
\begin{equation}
 \boldsymbol a_\pm\Psi=ig\sqrt{w_\pm}\int_0^\infty h_\pm(t)\otimes V_t\,dt .
 \label{eq:opt-insertion}
\end{equation}

\Ssubsection{The count term and the two optical derivatives}\label{sm:the-count-term-and-the-two-optical-derivatives}
Use the weighted cavity counts and response derivatives of Appendix~\ref{app:opt} at the chosen coupling $g$. For real waveforms $f,v$, set $E_v=W_v-C_v\Psi$, with $C_{fv}=\sum_j f(t_j)v(t_j)$ for cavity photon times $t_j$. Write $\mathbb E$ for the average over emission records. In record-averaged inner products the drift $vF\Psi$ cancels the cross term from the extra jump $-vd\Psi$ since $d^\dagger d=F$. Only the product of jump increments survives, giving
\begin{equation}
 \langle\Psi,E_v\rangle=0,\qquad \langle E_f,E_v\rangle=\mathbb E C_{fv}.
 \label{eq:opt-compensate}
\end{equation}
The leakage drift and jump derivatives $-vF/2$ and $vd/2$ give ket derivative $-E_v/2$. The detuning derivative is $iW_v$.

Thus $R_\kappa(f,v)=-\Re\langle C_f\Psi,E_v\rangle$ and $R_\delta(f,v)=-2\Im\langle C_f\Psi,W_v\rangle$. Expanding $W_v$ and extending bilinearly gives
\begin{align}
 \mathcal J(f,v)&=\mathbb E(C_fC_v)+\mathbb E C_{fv}-R_\kappa(f,v)-R_\kappa(v,f),\notag\\
 \langle W_{\bar f},W_v\rangle&=\mathcal J(f,v)+\tfrac i2\big(R_\delta(v,f)-R_\delta(f,v)\big).
 \label{eq:opt-gram}
\end{align}
The double sum in $C_fC_v$ includes coincident indices.

\Ssubsection{Heat and the centered two-mode matrix}\label{sm:heat-and-the-centered-two-mode-matrix}
For the waveform $H$ of Appendix~\ref{app:opt}, let $\mathbb E_\varphi$ denote the average over phase realizations. Then $\mathbb E_\varphi H(t)\bar H(u)=\langle h_+(t),h_+(u)\rangle$. Put $B_c=\mathbb E_\varphi\mathbb E|C_H|^2$, $n_c=\mathbb E C_1$, $U=\mathbb E_\varphi\mathcal J(H,\bar H)$ and $A=\Im\mathbb E_\varphi R_\delta(H,\bar H)$. Equations~\eqref{eq:opt-insertion} and \eqref{eq:opt-gram} give branch occupations $g^2w_\pm(U\pm A)$. Their difference determines heat and their sum gives the total occupation
\begin{equation}
 q=\omega(U+\Theta A),\qquad m=g^2(\Theta U+A).
 \label{eq:opt-heat}
\end{equation}
Splitting at $t=u$ recovers the force integrals in Eq.~\eqref{filter} with expectations taken at coupling $g$. The sign modulation $h(t)$ of the coupling in Sec.~\ref{sm:isolating-the-effect-of-timing} changes the dynamics and weights each integrand by $h(t)h(u)$.

Project each branch onto its impulse at zero (the carrier). For $H_p(t)=e^{-(\gamma_m+i\omega)t}$ this gives $ig\sqrt{n+1}\,W_{\bar H_p}$ and $ig\sqrt n\,W_{H_p}$. Define $U_p=\mathcal J(H_p,\bar H_p)$, $A_p=\Im R_\delta(H_p,\bar H_p)$, $X_p=\mathcal J(H_p,H_p)$ and $\mu_p=\mathbb E C_{H_p}$. For the carrier annihilators $a_i$ in branch order $i=+,-$, $G_{ij}=\langle a_i^\dagger a_j\rangle-\langle a_i^\dagger\rangle\langle a_j\rangle$ becomes
\begin{equation}
 G=g^2\begin{pmatrix}
 (n+1)(U_p+A_p-|\mu_p|^2)&\sqrt{n(n+1)}(X_p-\mu_p^2)\\
 \sqrt{n(n+1)}(\bar X_p-\overline{\mu_p}^2)&n(U_p-A_p-|\mu_p|^2)
 \end{pmatrix}.
 \label{eq:opt-two}
\end{equation}
The carrier occupation $p=g^2(\Theta U_p+A_p)$ exceeds $\Tr G$ by the squared displacement $e=g^2\Theta|\mu_p|^2$.

\Ssubsection{Limits of passive photon counting}\label{sm:why-passive-counts-do-not-suffice}
At $g=0$, conjugating an optical trajectory~\cite{Dalibard} reverses the Hamiltonian. Changing the sign of level 3 restores real $\Omega,G_{31}$, leaving $\Delta\mapsto-\Delta$ at two-photon resonance. Losses are unchanged apart from a fluorescence jump phase. A real time-dependent leakage rate $\lambda(t)$ preserves the argument since it multiplies the cavity jump by $\sqrt{\lambda(t)}$ and its no-jump decay term by $\lambda(t)$. Thus every direct record of jump times and channels retains its probability and the force kernel is conjugated, preserving $U_0,D_0$ and reversing $A_0$ (subscript 0 denotes $g=0$). With $q_0=\lim_{g\to0}q=q_B$, Sec.~\ref{sm:the-correlation-gram-operator-and-the-loss-of-purity} gives $c(+\Delta)-c(-\Delta)=2A_0=\big(q_0(+\Delta)-q_0(-\Delta)\big)/(\omega\Theta)$ with $A_0$ evaluated at positive detuning. The difference in $c$ is about 95.5 for 6,000 atoms (Table~\ref{tab:5}). This symmetry need not hold at finite coupling.

For $N=3$, $(\Omega,G_{31},\gamma)=(0.8,0.7,0.09)$, $\gamma_m=10^{-4}$, $\omega\simeq2.531$, $n\simeq4.072$, reversing $\Delta=1.1$ takes $(q_0,c)$ from $(16.91,12.80)$ to $(-8.77,11.69)$.

For any waveform $f$ write $C_f^{\rm det}=\sum_{j\ {\rm detected}} f(t_j)$ and $M_{\rm det}=C_1^{\rm det}$. With independent detection at efficiency $0<\eta\le1$, perfect timing and no background, distinct pairs survive with probability $\eta^2$ and diagonal terms with $\eta$. Thus $(|C_H^{\rm det}|^2-(1-\eta)M_{\rm det})/\eta^2$ estimates $B_c$ without bias after phase averaging. Its range has width at most $N^2/\eta^2$. For $N=3,\eta=0.8$, Hoeffding's inequality~\cite{hoeffding} gives $3.65\times10^6$ bursts as sufficient for absolute error 0.01 at 95\% confidence on $B_c$ alone.

\Ssection{Spectral bounds on the entropy of all emitted light}\label{sm:spectral-bounds-on-the-entropy-of-all-emitted-light}
Let $\rho_O$ and $\rho$ be the reduced states of the emitted light and the purified receiver, respectively. Their nonzero spectra coincide, so $S(O)=-\Tr(\rho\log\rho)$ in nats. Let $K=\boldsymbol a^\dagger\boldsymbol a$ count auxiliary quanta, $m=\langle K\rangle$ and $z_i=\langle a_i\rangle$ on the carriers, so $\|z\|^2=e$.

\Ssubsection{Occupation of sectors with two or more auxiliary quanta}\label{sm:occupation-of-sectors-with-two-or-more-auxiliary-quanta}
Here $\Psi$ denotes the evolving ket at time $t$ until emission is complete. Sum over cavity leaks up to $t$ on each record, setting $\mathsf C=\sum_j h_{t_j}$ and $\mathsf T=\sum_j h_{t_j}^{\otimes2}$, both of norm $\le N$. For $\alpha\ge0$ define
\[
 Y=\boldsymbol a\Psi,\qquad \epsilon=Y-i\alpha \mathsf C\Psi,\qquad
 \epsilon_2=\big((\boldsymbol a-i\alpha \mathsf C)^{\otimes2}+\alpha^2\mathsf T\big)\Psi .
\]
As in Eq.~\eqref{eq:opt-compensate}, for a vector $v$ a drift source $Fv$ and extra jump $-dv$ increase the squared norm at rate $\|\sqrt F v\|^2$. For $\epsilon$, $v=i\alpha h_t\Psi$, hence $\|\epsilon(\infty)\|^2=\alpha^2 n_c$.

Each emission reduces $\mathcal N=F+E_{22}+E_{33}$ by one at total rate operator $\Lambda=F+\gamma E_{33}$. Weighting the balance by $\mathcal N$ gives
\[
 \partial_t\langle\epsilon,\mathcal N\epsilon\rangle
 =-\langle\epsilon,\Lambda\epsilon\rangle+2\Re\langle\epsilon,i\alpha h_t F\Psi\rangle
 +\alpha^2\langle F(\mathcal N-1)\rangle .
\]
The decrease of $\langle\mathcal N(\mathcal N-1)/2\rangle$ bounds the integral of the last expectation by $N(N-1)/2$. Thus $J_f=\int_0^\infty\|\sqrt F\epsilon\|^2dt\le2\alpha\sqrt{n_cJ_f}+\alpha^2N(N-1)/2$, giving $\sqrt{J_f}\le\alpha L_f$ with $L_f=\sqrt{n_c}+\sqrt{N(N+1)/2}$.

In $\epsilon_2$, $\alpha^2\mathsf T$ cancels simultaneous increments, leaving $v=i\alpha(h_t\otimes\epsilon+\epsilon\otimes h_t)$ and $\|\epsilon_2(\infty)\|^2\le4\alpha^2J_f$. At completion $\boldsymbol a^{\otimes2}\Psi=\epsilon_2-\alpha^2\mathsf T\Psi+i\alpha\,\mathrm{Sym}(\mathsf C\otimes(Y+\epsilon))$, averaging slot permutations. Since $\|\mathsf C\Psi\|^2=B_c$, the parallelogram identity gives $\|Y+\epsilon\|^2=2m+2\alpha^2 n_c-\alpha^2 B_c$. Hence
\begin{equation}
 \langle K\mathbf1_{\{K\ge2\}}\rangle\le\langle K(K-1)\rangle
 \le f=\left(\alpha^2(2L_f+N)+N\alpha\sqrt{2m+2\alpha^2 n_c-\alpha^2 B_c}\right)^2 .
\end{equation}
In what follows, $f$ denotes the smaller of this bound and that from $\|Y+\epsilon\|\le\sqrt m+\alpha\sqrt N$ with $n_c=N$ in $L_f$. At finite time the vacuum expansion converges after two annihilations by $F\le N$, the order-$j$ field bound $j\,2^j\sqrt{j!}$ and the ordered integrals' factor $1/j!$. The nonnegative norm integrals converge monotonically through completion.

\Ssubsection{Lower bound from a three-dimensional compression}\label{sm:lower-bound-from-a-three-dimensional-compression}
Compress $\rho$ to the vacuum and the two one-quantum carrier states without renormalizing. Write $p_0$ for the vacuum probability, $u$ for the column of coherences with the vacuum, and $B_1$ for the two-carrier one-quantum block. Then
\[
 R=\begin{pmatrix}p_0&u^\dagger\\u&B_1\end{pmatrix},\qquad
 p_0\ge1-m,\quad D_{\ge2}=G^{\mathsf T}+zz^\dagger-B_1\succeq0,\quad
 \Tr D_{\ge2}\le f .
\]
The transpose gives density-matrix order. Both $D_{\ge2}$ and $z-u$ involve $K\ge2$, the latter with non-vacuum bra, so $\|z-u\|\le\sqrt{mf}$ by Cauchy--Schwarz. For $m<1/2$, the top eigenvalue $\nu$ of $R$ obeys $\nu-p_0=u^\dagger(\nu I-B_1)^{-1}u\le\|u\|^2/(1-2m)$. Interlacing with the decreasing eigenvalues $\lambda_j$ of $\rho$ gives
\begin{equation}
 \lambda_2+\lambda_3\ge\Tr R-\nu\ge b=p-f-\frac{(\sqrt e+\sqrt{mf})^2}{1-2m}.
\end{equation}
For $0\le x\le m$, expanding $uu^\dagger$ about $zz^\dagger$ yields
\[
 B_1-xI-\frac{uu^\dagger}{p_0-x}\succeq G^{\mathsf T}-(x+\mathcal E)I,\qquad
 \mathcal E=f+\frac{2\sqrt{emf}+mf+2me}{1-2m}.
\]
For $0<b<1/2$ set $\ell=\max(0,\min(b/2,\lambda_{\min}(G)-\mathcal E))$. If $\ell>0$, the Schur complement at $x=\ell$ gives $\lambda_3\ge\ell$. Thus $(1-b,b-\ell,\ell,0,\ldots)$ majorizes the spectrum and its entropy bounds $S(O)$ below. Increasing the projection to all one-quantum states gives $1-\lambda_1\ge b$ with $p=m$ and $e$ the full squared displacement.

\Ssubsection{Upper bound including the continuum of time modes}\label{sm:upper-bound-including-the-continuum-of-time-modes}
Displacing and rotating the carriers gives occupations $r_+\ge r_-$, the eigenvalues of $G$. For the remaining occupation $\delta=m-p$, let $\Psi_{\rm in}$ be the initial ket in the full Heisenberg dilation and set $\xi(t)=F(t)\Psi_{\rm in}$, $s=\gamma_m+i\omega$, $s_\pm=\gamma_m\mp i\omega$. The residual waves are isometric to
\[
 Y_\pm(u)=g\sqrt{2\gamma_m w_\pm}\int_u^\infty e^{-s_\pm(t-u)}\xi(t)\,dt,\qquad
 \sum_\pm\|Y_\pm\|_{L^2}^2=\delta ,
\]
since for $t\ge v$ the kernel overlap $e^{-\bar s_\pm(t-v)}-e^{-\bar s_\pm t-s_\pm v}$ subtracts the carrier. With the lifetime bound $C_*$ of Sec.~\ref{sm:verification-in-the-unrestricted-mechanical-space}, we have $\int_0^\infty t^j\|\xi(t)\|^2dt\le J_j=j!C_*^j N(N+1)/2$. Hence
\[
 \sum_\pm\|Y_\pm'\|_{L^2}^2\le U_*=(|s|\sqrt\delta+\alpha\sqrt{2\gamma_m J_0})^2,\qquad
 \sum_\pm\|uY_\pm\|_{L^2}^2\le V_*=8\gamma_m\alpha^2J_4/9 .
\]
The first bound follows by differentiation. For the second, integration by parts for $l(u)=\int_u^\infty\|\xi(t)\|dt$ gives $\|ul\|_{L^2}\le(2/3)\sqrt{J_4}$, initially with finite upper limit.

For $\delta>0$ expand $Y_\pm$ in the half-line Neumann eigenbasis of $-b_*\partial_u^2+u^2/b_*$ with $b_*=\sqrt{V_*/U_*}$. Let $y_{\pm k}$ be the squared norm of the coefficient of mode $k\ge0$. The quadratic form bounds these occupations by $\sum_{\pm,k}(1+4k)y_{\pm k}\le b_*U_*+V_*/b_*=2\sqrt{U_*V_*}$. Writing $H$ for Shannon entropy in nats, we obtain $H(y_{\pm k}/\delta)\le\log2+\phi(\sqrt{U_*V_*}/(2\delta))$ by the geometric maximum-entropy bound. Here $\phi(x)=(1+x)\log(1+x)-x\log x\le1+\log(1+x)$. Convexity of $(1+x)\log(1+x)$ gives $\sum\phi(y_{\pm k})\le\phi(\delta)+\delta H(y_{\pm k}/\delta)$. The product thermal state exists for summable occupations. Without assuming Gaussianity, relative entropy against this state gives
\begin{equation}
 S(O)\le\phi(r_+)+\phi(r_-)+\phi(\delta)
 +\delta\left(\log2+1+\log\left(1+\frac{\sqrt{U_*V_*}}{2\delta}\right)\right).
\end{equation}
The residual bound increases from zero. Given only $\Tr G$, concavity bounds the carrier terms by $2\phi((p-e)/2)$. Use $\ell=0$ in the lower bound.

\Ssection{The correlation Gram operator and the loss of purity}\label{sm:the-correlation-gram-operator-and-the-loss-of-purity}

\Ssubsection{The energy and entropy traces}\label{sm:the-energy-and-entropy-traces}
At $g=0$ let $\psi_0$ be the outgoing optical ket and $v_t$ its counterpart with $F$ inserted at $t$. Set $P_\perp=1-|\psi_0\rangle\langle\psi_0|$. For a complete orthonormal temporal basis $\{e_j\}$ on the half-line and $\sigma=\pm1$, define the operator $V$ by its columns $V_{\sigma j}$. Its Gram operator $M$ and the branch sign operator $J$ are given by
\begin{equation}
 V_{\sigma j}=\sqrt{w_\sigma}\int_0^\infty
 \langle e_j,h_\sigma(t)\rangle P_\perp v_t\,dt,\quad
 M=V^\dagger V,\qquad J_{\sigma j,\sigma' k}=\sigma\,\delta_{\sigma\sigma'}\delta_{jk}.
\end{equation}
By Sec.~\ref{sm:lifetime-of-the-emitting-sectors}, $\int\|v_t\|dt<\infty$, so Parseval's identity makes $V$ Hilbert--Schmidt. Projecting out $\langle\psi_0,v_t\rangle=\mu(t)$ removes $D_0$ per unweighted branch. Sec.~\ref{sm:recovering-force-correlations-from-the-cavity-output} gives
\[
 d_\pm=\sum_j\|V_{\pm j}\|^2=w_\pm(U_0-D_0\pm A_0),\qquad
 \Tr(JM)=q_0/\omega-D_0=d_+-d_- .
\]
Heat therefore depends on the eigenvectors' orientation relative to $J$, whereas $c=\Tr M=d_++d_-\ge|q_0/\omega-D_0|$ (Sec.~\ref{sm:continuum-entropy-at-weak-coupling}). At $q_0=0$, $c\ge D_0>0$ for $\gamma_m>0$ and $\mu\ne0$. Indeed $0\le\mu\le N$ and $\int\mu=n_c\le N$ ensure square integrability. Extend $\mu$ by zero to negative times and set $\widehat\mu(\nu)=\int_{\mathbb R}e^{-i\nu t}\mu(t)\,dt$. Fourier transformation of $e^{-\gamma_m|t|}\cos(\omega t)$ gives
\[
 D_0=\int_{\mathbb R}\frac{d\nu}{2\pi}\,|\widehat\mu(\nu)|^2
 \sum_{\sigma=\pm1}\frac{\gamma_m}{\gamma_m^2+(\nu-\sigma\omega)^2}>0 .
\]

For finitely many contacts, reading the initial bare number of the mirror and contacts from the inert copies is equivalent to a projective measurement because the thermal input is number diagonal. Let $K_\pm=\boldsymbol a_\pm^\dagger\boldsymbol a_\pm$ count auxiliary quanta in each branch, so $K=K_++K_-$. The change $\Delta K$ in bare receiver energy in units of $\hbar\omega_m$ therefore has the law of the final difference $K_+-K_-$ (Sec.~\ref{sm:energy-and-the-two-thermal-fields}). Since $|(K_+-K_-)^2-K|\le K(K-1)$, the continuum bounds of Sec.~\ref{sm:spectral-bounds-on-the-entropy-of-all-emitted-light} give
\[
 |\langle(\Delta K)^2\rangle-m|\le f,\qquad M_2=\lim_{g\to0}\langle(\Delta K)^2\rangle/g^2=\Theta U_0+A_0 ,
\]
using Eq.~\eqref{eq:opt-heat} and $f=O(g^4)$ below. The second moment can differ from $m$ at finite coupling.

\Ssubsection{Continuum entropy at weak coupling}\label{sm:continuum-entropy-at-weak-coupling}
By Eqs.~\eqref{eq:opt-insertion} and \eqref{eq:opt-compensate}, the full squared displacement is $e_{\rm all}=g^2\Theta D(g)$, where
\[
 D(g)=\mathbb E_\varphi|\mathbb E C_H|^2
 =\iint_{t,u\ge0}e^{-\gamma_m|t-u|}\cos(\omega(t-u))\langle F(t)\rangle\langle F(u)\rangle\,dt\,du .
\]
The inner average is over emission records at fixed $H$. Thus $D(0)=D_0$ and the centered occupation is
\begin{equation}
 y=m-e_{\rm all}=g^2\{\Theta(U(g)-D(g))+A(g)\}.
\end{equation}
At fixed $N$ and fixed positive $\Omega,\gamma,\gamma_m,\omega,n$, compensation gives $\sqrt m\le\alpha(N+\sqrt{n_c})$, hence $f=O(g^4)$. Sec.~\ref{sm:lower-bound-from-a-three-dimensional-compression} with all modes gives $1-\lambda_1\ge y-O(g^4)$. After displacement the vacuum weight is at least $1-y$, so $1-\lambda_1\le y$. The binary entropy of this split bounds $S(O)$ below by $y\log(1/g^2)-O(g^2)$ even if $y/g^2\to0$.

Displacement projects the annihilated waves perpendicular to $\Psi$, increasing neither weighted norm in Sec.~\ref{sm:upper-bound-including-the-continuum-of-time-modes}. Since $U_*,V_*=O(g^2)$, a displaced residual occupation $g^2x$ contributes at most $O(g^2[x+x\log(1+C/x)])$ beyond $\phi(g^2x)$ for a constant $C>0$ independent of $g$. This is uniformly $O(g^2)$ for bounded $x\ge0$, as is the remainder in $\phi(g^2x)=g^2x\log(1/g^2)+O(g^2)$. The two carrier occupations and the displaced residual occupation sum to $y$, matching the lower bound through logarithmic order. For related perturbative entropy scaling, see Ref.~\cite{pert}.

On $[0,t_c]^2$ with time cutoff $t_c$, Duhamel's identity bounds changes in force correlations and products of means by $O(|g|t_c)$. In the telescoping expansion the interaction on the decoupled vacuum costs at most $|g|\sqrt\Theta N$ and each of at most two insertions costs $N$. Integration gives $O(|g|t_c^3)$, with tail $O(e^{-t_c/(4C_*)})$ by Cauchy--Schwarz and Sec.~\ref{sm:lifetime-of-the-emitting-sectors}, uniformly in $g$. Taking $t_c=8C_*\log(1/|g|)$ gives
\begin{equation}
 S(O)=g^2\log(1/g^2)\,c+O(g^2),\qquad c=\Theta(U_0-D_0)+A_0=\Tr M .
\end{equation}
This proof gives no uniform remainder as $N$ increases.

\Ssubsection{Interference across emissions}\label{sm:interference-across-emissions}
Split each record's insertion integral by the number $\ell$ of preceding emissions, including fluorescence. Applying the same global $P_\perp$ to each part gives $V=\sum_\ell V_\ell$ without conditioning, so
\begin{equation}
 c=\sum_\ell\Tr(V_\ell^\dagger V_\ell)+2\Re\sum_{\ell<k}\Tr(V_\ell^\dagger V_k).
 \label{eq:interference}
\end{equation}
Cross terms of either sign describe interference between intervals irrespective of exit channel. Inserting $J$ in both traces gives $q_0/\omega-D_0$. Omitting $P_\perp$ in that sum restores the mean force.

\Ssection{Verification in the unrestricted mechanical space}\label{sm:verification-in-the-unrestricted-mechanical-space}

\Ssubsection{Lifetime of the emitting sectors}\label{sm:lifetime-of-the-emitting-sectors}
For a time cutoff $t_c$ and any initial state on $\mathcal N\le N$, including mirror correlations, let $b_0=\langle\mathcal N(0)\rangle$, $I_{t_c}=\int_0^{t_c}\langle E_{22}\rangle\,dt$. Pressure commutes with $\mathcal N$ and $E_{32}$, so the full generator $\mathcal L$ of Sec.~\ref{sec:model} gives $\partial_t\langle\mathcal N\rangle=-\langle\Lambda\rangle$ and
\[
 \mathcal L^\dagger E_{32}=(-i\Delta-\gamma/2)E_{32}+i\Omega(E_{22}-E_{33})+iG_{31}d^\dagger E_{12}.
\]
By Cauchy--Schwarz, $|\langle E_{32}\rangle|^2\le\langle E_{22}\rangle\langle E_{33}\rangle$ and $|\langle d^\dagger E_{12}\rangle|^2\le N\langle F\rangle\langle E_{22}\rangle$ since $E_{21}E_{12}\le N E_{22}$. Integrating with $\int\langle\Lambda\rangle dt\le b_0$ and endpoint coherences bounded by $b_0/2$ gives
\[
 \Omega I_{t_c}\le(1+\Omega/\gamma)b_0+H_*\sqrt{I_{t_c} b_0},\qquad H_*^2=(\Delta^2+\gamma^2/4)/\gamma+G_{31}^2 N .
\]
For $\Omega,\gamma>0$, $\langle\mathcal N\rangle$ is therefore integrable and decreases to zero. Dropping the vanishing final coherence and solving the quadratic yields
\begin{equation}
 \int_0^\infty\langle\mathcal N\rangle dt\le C_*b_0,\qquad
 C_*=1+\gamma^{-1}+\left(\frac{H_*+\sqrt{H_*^2+4\Omega(1/2+\Omega/\gamma)}}{2\Omega}\right)^2 .
 \label{eq:reslife}
\end{equation}
Restarting at each time and integrating successively gives $\int t^j\langle\mathcal N\rangle dt\le j!C_*^{j+1}b_0$. Since $-\partial_t\langle\mathcal N(\mathcal N+1)/2\rangle=\langle\mathcal N\Lambda\rangle\ge\langle F^2\rangle$, integration by parts gives
\[
 \int_0^\infty t^j\langle\mathcal N\Lambda\rangle dt\le j!C_*^j J_0,\quad J_0=N(N+1)/2,\qquad
 \int_0^\infty e^{t/(2C_*)}\langle F^2\rangle dt\le2J_0 .
\]

\Ssubsection{Resolvents and translation of residuals to observables}\label{sm:resolvents-and-translation-of-residuals-to-observables}
Restrict the evolution $T_t$ and its generator $\mathcal L$ to $\mathcal N>0$, retaining all jumps within these sectors. Emission and force cease at zero. Put $R_z=\int_0^\infty e^{-zt}T_t\,dt$ for $\Re z\ge0$ and, for a trace-class operator $Y$, write $\ell(Y)=\Tr(FY)$ and $\|Y\|_1=\Tr|Y|$. Complete positivity applied to the block with diagonals $|Y^\dagger|,|Y|$ and upper off-diagonal $Y$ gives $T_tY=A_t^{1/2}K_tB_t^{1/2}$ for transformed diagonals $A_t,B_t$ and a contraction $K_t$. Thus $\|FT_tY\|_1^2\le\Tr(F^2A_t)\Tr B_t$. Integrating by Cauchy--Schwarz, using both photon fluxes for $dT_tYd^\dagger$, yields
\[
 \|R_zY\|_1\le NC_*\|Y\|_1,\quad |\ell(R_zY)|\le N\|Y\|_1,\quad
 \|\mathcal M R_zY\|_1\le k_{\mathcal M}\|Y\|_1 .
\]
For $\mathcal M Y=dYd^\dagger,\{F,Y\}/2,i[F,Y]$, denoted $\mathcal J_c,\mathcal S,\mathcal C$ on positive sectors, the constants are $N,L_*,2L_*$ respectively, with $L_*=\sqrt{J_0NC_*}$.

For initial state $\rho_0$ set $Y_z=R_z\rho_0$, $H_{\mathcal M,z}=R_s\mathcal M Y_z$. Then $U=2\Re\ell(H_{\mathcal S,0})$, $A=\Im\ell(H_{\mathcal C,0})$. Replacing $0$ by $2\gamma_m$ yields $U_p,A_p$. Also $X_p=2\ell(H_{\mathcal S,2s})$, $\mu_p=\ell(Y_s)$, $n_c=\ell(Y_0)$ and $B_c=n_c+2\Re\ell(H_{\mathcal J_c,0})$. For trial operators $\widehat Y_z,\widehat H_{\mathcal M,z}$, suppose $r,h$ bound the respective trace norms of $\rho_0-(z-\mathcal L)\widehat Y_z$ and $\mathcal M\widehat Y_z-(s-\mathcal L)\widehat H_{\mathcal M,z}$. Substitution gives
\begin{equation}
 |\ell(H_{\mathcal M,z}-\widehat H_{\mathcal M,z})|\le N(h+k_{\mathcal M}r).
 \label{eq:resmark}
\end{equation}
Error $f_{\mu_p}$ in $\mu_p$ contributes at most $f_{\mu_p}(2N+f_{\mu_p})$ to $\mu_p^2$ or $|\mu_p|^2$.

\Ssubsection{Thermal polynomial trials and integer verification}\label{sm:thermal-polynomial-trials-and-integer-verification}
For each optical matrix element $Y$ of a trial or defect, take the trace over the mirror with independent variables $u,v$. Put $Z_Y(u,v)=e^{-nuv/\Theta}\Tr_{\rm m}(e^{u b^\dagger/\sqrt\Theta}e^{v b/\sqrt\Theta}Y)$. With $|w\rangle$ a coherent state of the mirror and $P(w)=e^{-|w|^2/n}/(\pi n)$, for nonnegative integers $k,l$ the inverse image of $u^kv^l/\sqrt{k!l!}$ is
\[
 T_{kl}=\frac{(-\sqrt\Theta)^{k+l}}{\sqrt{k!l!}}\int_{\mathbb C}
 \partial_{\bar w}^k\partial_w^l P(w)\,|w\rangle\langle w|\,d^2w .
\]
Integration by parts proves this and $\int|\partial_{\bar w}^k\partial_w^lP|^2/P\,d^2w=k!l!/n^{k+l}$ since only the leading term survives. Thus $\|T_{kl}\|_1\le(\Theta/n)^{(k+l)/2}\le2^{k+l}$ in Sec.~\ref{sm:equal-heat-from-few-atom-pulses}. Gaussian tails ensure generator-domain membership. The free generator multiplies by $-\gamma_m(k+l)+i\omega(k-l)$. Left multiplication by $b+b^\dagger$ acts as $\sqrt\Theta(\partial_u+\partial_v)+(nu+(n+1)v)/\sqrt\Theta$, with $n,n+1$ exchanged on the right. Degree-six trials thus have full defects through degree seven.

After $j<N$ emissions, the ket and bra each have photon number equal to the level-1 population minus $j$. Simultaneous permutations~\cite{bastin} keep fluorescence on the same atom on both sides. Orbit multiplicities recover 106 and 1,139 labeled pairs for $N=2,3$. On the grid $1/D_*$, $D_*=10^{29}$, integer square roots enclose coefficients $u\sqrt v$ for rational $u,v$. Each inexact coefficient multiplying $x$ costs at most $(|\Re x|+|\Im x|)/D_*$. Products are exact in units $D_*^{-2}$. Summing absolute real and imaginary defects and allowances with multiplicities and weights $2^{k+l}$ bounds the trace norms in Eq.~\eqref{eq:resmark} independently of the solver.

\Ssubsection{Uniform bounds and existence of heat matches}\label{sm:uniform-bounds-and-existence-of-heat-matches}
For the real parameter ranges of Sec.~\ref{sm:equal-heat-from-few-atom-pulses}, continue $\Delta$ or $\gamma$ into a complex disk of radius $r_\Delta$ or $r_\gamma$ about its real value, one parameter at a time. The no-jump drift equals the physical drift at $(\Re\Delta,\gamma+2\Im\Delta)$ for complex $\Delta$ or $(\Delta-\Im\gamma/2,\Re\gamma)$ for complex $\gamma$. Only fluorescence amplitudes differ. Their squared ratios to physical amplitudes are bounded at real center $\gamma$ by
\[
 K_\Delta=\frac{\gamma}{\gamma-2r_\Delta}\le\frac53,\qquad
 K_\gamma=\frac{\gamma}{\sqrt{\gamma^2-r_\gamma^2}}\le\frac54,\qquad
 r_\Delta=0.01,\quad r_\gamma=0.02 .
\]
Both disks admit analytic jump square roots. Each record has at most $N$ fluorescence factors. Compensation bounds each physical unweighted force wave, including carrier projections, by $N+\sqrt N$. Continuing the bra as the adjoint ket at the conjugate argument therefore bounds force inner products by $M_F=K_\xi^N(N+\sqrt N)^2$ for $\xi\in\{\Delta,\gamma\}$. Bounded perturbations give finite-time analyticity. On completed records, local boundedness and convergence on the real interval give a holomorphic limit.

The modulus bounds for $q$, $(m,p)$, $e$, $n_c$ and $B_c$ are respectively $\omega\Theta M_F$, $g^2\Theta M_F$, $g^2\Theta N^2K_\xi^{2N}$, $NK_\xi^N$ and $N^2K_\xi^N$. For bound $M$ on disks of radius $r$, Cauchy's estimate bounds the second derivative by $2M/r^2$. Linear interpolation on half-width $h$ costs at most $M(h/r)^2$. Positive weights make errors additive on rectangles, covering every heat match including multiple roots.

\Ssection{Equal heat from few-atom pulses}\label{sm:equal-heat-from-few-atom-pulses}
We first establish heat matches at $g=0.003$ and $\gamma_m=10^{-4}$, with all fluorescence channels and a fresh thermal receiver for each pulse. Secs.~\ref{sm:isolating-the-effect-of-timing} and \ref{sm:interference-between-emission-intervals} isolate timing and interference at leading order. The bounds in Sec.~\ref{sm:verification-in-the-unrestricted-mechanical-space} use unrounded parameters. The nominal values quoted here are rounded.

\Ssubsection{Six photons at the same apparatus setting}\label{sm:six-photons-at-the-same-apparatus-setting}
Compare three two-atom pulses with two three-atom pulses at $\Omega=1.6$, $G_{31}=1.36$, $\omega\simeq3.156$ and $n\simeq1.785$. Subscripts on $q,m$ here count atoms per pulse. In a box of half-width $10^{-7}$ about $(\Delta,\gamma)\simeq(1.868,0.05295)$, $2q_3-q_2$ has signs $+,-$ on the lower and upper detuning faces and $2q_2-q_3$ has signs $-,+$ on the decay faces. Including interpolation, the margins exceed $2.90\times10^{-7}$ and $7.33\times10^{-7}$, respectively. The Poincaré--Miranda theorem gives a common zero, hence $q_2=q_3=0$.

Both directions then carry half the occupation. In units of $10^{-6}$ the total occupations are 50.06--50.07 (pairs) and 41.22--41.23 (triples). Independence and zero means make the second moments of the total energy change $\Delta K$ additive, giving 49.39--50.73 and 40.23--42.22 in the same units (Sec.~\ref{sm:the-energy-and-entropy-traces}).

Grouping the photons in triples lowers $S(O)$ by more than $9.73\times10^{-5}$ nat. The outer entropy bounds give a reduction of 16.61--20.09\% for both $S(O)$ and $E_{\rm in}-F_O$ at zero heat. Including all 24 orderings of four force insertions narrows this to 17.73--18.13\%.

\begin{figure}[!htbp]
\centering\includegraphics[hiresbb,width=.9\linewidth]{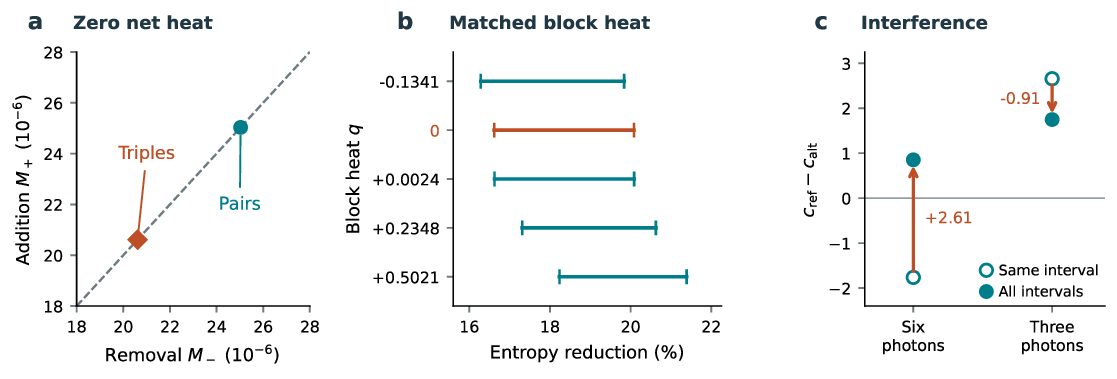}
\caption{Optical entropy of six-photon pulse trains at equal heat.
(a) At zero heat, the addition and removal occupations $M_+$ and $M_-$ each equal half the total occupation of the pulse train. The markers show the upper endpoints of intervals narrower than the symbols.
(b) Bars bound the entropy reduction on going from three two-photon pulses to two three-photon pulses at five matched heats $q=3q_2=2q_3$. The nonzero values are approximately $-0.134,+0.00235,+0.235,+0.502$. Equal spacing separates the values near zero.
(c) Arrows show how interference between intervals changes $c_{\rm ref}-c_{\rm alt}$ from the within-interval value (open) to the total (filled) at nominal settings. Differences are pairs minus triples for six photons and positive minus negative detuning for three.}
\label{fig:small}
\end{figure}

At $\gamma=0.050,0.053,0.057,0.060$, $2q_3-3q_2$ also changes sign across brackets of half-width $10^{-7}$ centered near $\Delta=1.892,1.867,1.827,1.784$. The same ordering holds at these matches (Fig.~\ref{fig:small}).

\par\noindent\textbf{Purity of all emitted light.}
If the largest eigenvalue of the single-pulse state $\rho_O$ is $1-d_{\rm eig}$, the remaining squared eigenvalues sum to at most $d_{\rm eig}^2$. The displaced vacuum has probability at least $1-m+e$, so $b\le d_{\rm eig}\le u=m-e<1/2$ with $b$ from Sec.~\ref{sm:spectral-bounds-on-the-entropy-of-all-emitted-light}. For two copies of a train of $k$ identical independent pulses the probability $p_-^{(k)}$ of the antisymmetric outcome under exchange of the two trains satisfies
\[
 \frac{1-(1-2b(1-b))^k}{2}\le p_-^{(k)}
 =\frac{1-(\Tr\rho_O^2)^k}{2}\le\frac{1-(1-u)^{2k}}{2}.
\]
At the common zero $10^6p_-^{(k)}$ is 45.82--46.55 for three pairs and 37.84--38.89 for two triples. For a single pulse $p_-^{(1)}/g^2\to c$ by Sec.~\ref{sm:continuum-entropy-at-weak-coupling}. Sec.~\ref{sm:two-copy-purity-measurement-for-few-atoms} treats collection through the cavity alone.

\Ssubsection{Three photons in one pulse}\label{sm:three-photons-in-one-pulse}
For $N=3$, $(\Omega,G_{31},\gamma)=(0.8,0.7,0.09)$, $\omega\simeq3.560$ and $n\simeq2.367$, take $\Delta\simeq1.400$ as reference. The alternative heat minus the reference heat changes sign from positive to negative across a bracket of half-width $10^{-7}$ near $\Delta=-3.423$, with margins above $1.30\times10^{-7}$. At the match $q\simeq1.94035$ and the entropy drops by 51.38--55.71\%.

\Ssubsection{Isolating the effect of timing}\label{sm:isolating-the-effect-of-timing}
Keep $N,\Omega,G_{31},\gamma,\gamma_m$ from Sec.~\ref{sm:three-photons-in-one-pulse} and set $\Delta=-1.4$, $\omega=2.36$ and $n=1.1$. In $-gh(t)F(b+b^\dagger)$ take $h=+1$ except on $(x,y)$ and $(16.4,23)$, where $h=-1$. This preserves the entire count distribution at $g=0$ and the instantaneous second moment of $hF$ there. Pairs of times separated by an odd number of switches contribute with reversed sign.

For $(x,y)\simeq(0.7968,9.7534)$ and $(8.2478,10.3371)$, $c$ rises from 3.13 to 3.89 (24.1\%). In units of $\hbar\kappa g^2$ the two schedules agree numerically to leading order in heat (0.9700), mean-force heat (0.6592), switching work (0.3589), contact work ($3.38\times10^{-4}$) and optical energy shift ($-0.6108$). At $g=0.003$ a 48-level oscillator calculation resolves distinct heats, $q=0.970042$ and $0.970079$.

\Ssubsection{Interference between emission intervals}\label{sm:interference-between-emission-intervals}
At the nominal six-photon settings $c$ falls from 5.17 to 4.32 as the mean cavity count rises from 5.583 to 5.607. Interference adds $+2.61$ to the within-interval difference of $-1.76$ (pairs minus triples), reversing its sign. For Sec.~\ref{sm:three-photons-in-one-pulse} it reduces the difference of 2.65 by 0.91. These values use the weak-coupling response in Eq.~\eqref{eq:interference}.

\Ssection{Free energy and recoverable work}\label{sm:free-energy-and-recoverable-work}
\Ssubsection{Optical moments and control work}\label{sm:optical-moments-and-control-work}
For optical channel $j$, let $L_j$, $N_j$, and $E_j$ denote the jump operator, photon count, and mean emitted energy. Differentiating the output correlation at positive delay gives the symmetric first moment relative to $\omega_{\rm c}=\omega_L+\omega_{21}$,
\begin{equation}\label{eq:envelope}
 \frac{E_j-\hbar\omega_{\rm c}\langle N_j\rangle}{\hbar\kappa}
 =\int_0^\infty\Re\langle L_j^\dagger[L_j,\mathcal H]\rangle\,dt .
\end{equation}
The dissipative derivative is a real multiple of the lowering operator and gives no shift. The symmetric prescription fixes the moment in the Markov model.

For Sec.~\ref{sm:isolating-the-effect-of-timing}, $W_{\rm ctrl}=W_{\rm sw}-Q_i$, where $W_{\rm sw}$ is the work of changing $h$. For each switch let $\Delta h=h(t^+)-h(t^-)$. Evaluating the switching term at those instants gives
\[
 \frac{W_{\rm sw}}{\hbar\kappa}=-g\sum_{\rm switches}\Delta h\,\langle F(b+b^\dagger)\rangle,\qquad
 \frac{Q_i}{\hbar\kappa}=-2\gamma_m g\int_0^\infty h(t)\Re\langle Fb\rangle\,dt .
\]
At constant coupling $h=1$ and $W_{\rm sw}=0$. For a finite receiver the pure source endpoints and absence of other records give $S(OB)=S(\tau_B)$. Adding $I(O{:}B)$ to the Gibbs identity $D(\rho_B\Vert\tau_B)=Q_B/(\kb T)-S(B)+S(\tau_B)$ yields Eq.~\eqref{cost}. Take the continuum limit after the entropies of the physical receiver, excluding its inert copy, cancel.

\Ssubsection{Independent energy checks}\label{sm:independent-energy-checks}
Here shifts are relative to the carrier in Eq.~\eqref{eq:envelope}, and combined shifts include both cavity emission and fluorescence. In units of $\hbar\kappa$ the nominal two- and three-atom cavity shifts in Sec.~\ref{sm:six-photons-at-the-same-apparatus-setting} are $+0.165$ and $+0.229$ per pulse. Fluorescence leaves a combined shift of about $3.57\times10^{-10}$. In Sec.~\ref{sm:three-photons-in-one-pulse} the combined shift is $-1.75\times10^{-5}$ at either detuning. Separate integrals of drive current, optical moments and receiver flux through relaxation give a residual below $4.2\times10^{-15}$ at 64 oscillator levels. Increasing the cutoff from 48 to 64 shifts the heat by less than $1.62\times10^{-11}$. These checks leave the omitted levels uncontrolled.

With the carrier fixed and contact work included over the heat-matching boxes, Eq.~\eqref{cost} gives estimated gains in $F_O/(\hbar\kappa)$ of $[6.65,8.73]\times10^{-4}$ for six photons and $[1.72,1.96]\times10^{-3}$ for three. Here $\kb T/(\hbar\kappa)=\omega/\ln(1+1/n)$. Retuning the carrier also changes the supply.

\Needspace{6\baselineskip}
\Ssubsection{A crossing of cumulative eigenvalue sums}\label{sm:a-crossing-of-cumulative-eigenvalue-sums}

For decreasing radiation eigenvalues $p_j$ put $T_r=1-\sum_{j\le r}p_j$. Let $\delta_{\rm alt}$ denote the value at negative detuning minus the value at positive detuning. At the heat match of Sec.~\ref{sm:three-photons-in-one-pulse} we have $\delta_{\rm alt}p_1>1.56\times10^{-5}$ and $\delta_{\rm alt}T_6>7.4\times10^{-11}$. The first cumulative sum increases and the sixth decreases, excluding majorization in either direction.

\par\smallskip\noindent\emph{Temporal modes.} 
Project the purified receiver's centered normal matrix in density order onto two carriers and, per residual branch, 40 Laguerre functions $2e^{-2t}L_j(4t)$ at positive detuning or 48 at negative detuning. Here $L_j$ is the ordinary Laguerre polynomial of degree $j$, starting at $j=0$. Denote the projection onto the retained modes by $P$. This gives $G_P=g^2D_w(T+T^\dagger-\boldsymbol{\mu}\boldsymbol{\mu}^\dagger)D_w$, with time-ordered force pairs $T$ and the column of unweighted mode means $\boldsymbol{\mu}$. The diagonal $D_w$ restores $\sqrt{w_\pm}$ and multiplies residual modes by $\sqrt{50/49}$ because their amplitude was computed with $\lambda=7/500$ in place of $\sqrt{2\gamma_m}$.

For a complex variable $z$ the Laguerre translation multiplier $e^{-2t(1+z)/(1-z)}$ has unit modulus almost everywhere on the unit circle. Its two-time overlap has modulus $e^{-2|t-u|}$ by the constant Fourier coefficient. Integration over a square of side $t$ bounds the squared transfer norm by $\lambda^2t$. For trace-norm defects $E_X,E_Y,E_Z$ before and after insertion and in the mean, Sec.~\ref{sm:verification-in-the-unrestricted-mechanical-space} bounds errors in $T,\boldsymbol{\mu}$ respectively by
\[
 NL_*(1+2\lambda^2 C_*)E_X+B_YE_Y,\qquad B_YE_Z,
 \quad B_Y=N(1+\lambda^2 C_*).
\]
Degree-seven trials include defects through degree eight. Using \(C_*\le70\) and \(C_*\le242\) for positive and negative detuning, respectively, the errors in cumulative sums for \(G_P\) are below \(2.364\times10^{-12}\) and \(6.544\times10^{-12}\). These include centering and diagonalization. For a matrix \(U\) of approximate eigenvectors and a diagonal matrix \(\Lambda_P\) of approximate eigenvalues, the latter error is bounded by \(\|G_P-U\Lambda_P U^\dagger\|_1+3\eta\sum_j|(\Lambda_P)_{jj}|\) by polar decomposition, where \(\eta=\|U^\dagger U-I\|_1<1/2\).

\par\smallskip\noindent\emph{From occupations to the state.} 
Displace all modes by their means. The entire one-quantum density block of the displaced state is \(B_1=G_{\rm all}-D_{\ge2}\) for the full centered normal matrix \(G_{\rm all}\) in density-matrix order. Let \(f_c\) bound the displaced second factorial moment \(\langle K(K-1)\rangle\) and \(f_R\) its part involving a residual mode. For the carrier projector \(C\), \(D_{\ge2}\ge0\), \(\Tr D_{\ge2}\le f_c\) and \(\Tr((I-C)D_{\ge2})\le f_R\). With \(m_R=m-p\), \(z_*=e+m_R\) and uncentered residual factorial bound \(f_{\rm rem}\), expanding both displaced annihilators gives the bound
\[
 \sqrt{f_R}=\sqrt{f_{\rm rem}}+2\sqrt{em_R+m_R m}+\sqrt{2z_*m_R}.
\]
Adding the displaced carrier contribution from all 24 time orders gives upper bounds of \(2.453\times10^{-9}\) and \(7.611\times10^{-10}\) on \(f_c\), respectively.

Write \(P_k\) for the projector onto the \(k\) leading eigenvectors of \(B_1\), with \(k\ge2\). The complementary eigenvalues are at most \(m_R\) by interlacing. The carrier block is bounded below by \(r_--f_c\) and its coupling to the complement has norm at most \(\sqrt{mm_R}\). The separated spectra thus give
\(\|(I-P_k)C\|\le s_*=\min\{1,\sqrt{mm_R}/(r_--f_c-m_R)\}\)
for positive denominator. Consequently \(\Tr((I-P_k)D_{\ge2})\le(s_*\sqrt{f_c}+\sqrt{f_R})^2\). For the eigenvalue tail \(\tau_k\) of \(G_{\rm all}\) after rank \(k\), the vacuum Schur bound of Sec.~\ref{sm:spectral-bounds-on-the-entropy-of-all-emitted-light} and the probability bound \(f_c/2\) on higher sectors yield
\begin{align*}
 \tau_k-(s_*\sqrt{f_c}+\sqrt{f_R})^2-\frac{mf_c}{1-2m}
 &\le T_{k+1}\le\tau_k+f_c/2,\\
 m-z_*-f_c/2-\frac{mf_c+f_c/2}{1-2m}
 &\le 1-p_1\le m-e .
\end{align*}
The upper bound uses the vacuum and the first $k$ modes of $G_{\rm all}$. For the lower bound compress to the vacuum and all one-quantum states and apply interlacing. Zero displaced mean bounds the squared coherence of these sectors by $mf_c$. The projected tail bounds $\tau_k$ below. Subtracting the projected displacement weight and first $k$ projected eigenvalues from $m$ bounds it above.

\par\smallskip\noindent\emph{Exact heat match.} 
Refining the bracket in Sec.~\ref{sm:three-photons-in-one-pulse} to half-width \(10^{-10}\) gives heat differences in \([1.18,1.50]\times10^{-10}\) and \([-1.51,-1.19]\times10^{-10}\) at the two ends. Let \(\delta\Delta\) be the detuning shift from the bracket center to the root. Duhamel's identity for \(-\delta\Delta E_{33}\), \(E_{33}^2\le\mathcal N\Lambda/\gamma\) and the lifetime moments bound the purified output distance by \(2|\delta\Delta|\sqrt{C_*J_0/\gamma}\le2.541\times10^{-8}\). As the distance to possibly unnormalized kets of Schmidt rank at most \(r\), \(\sqrt{T_r}\) changes by at most this amount. At the root \(T_6\le5.08351\times10^{-9}\) for the reference and \(T_6\ge5.15752\times10^{-9}\) for the alternative. The source data include these bounds but omit the intermediate integer trials for this spectral calculation.

\Ssubsection{Dependence on the recovery Hamiltonian}\label{sm:dependence-on-the-recovery-hamiltonian}

For a recovery Hamiltonian $H$ with increasing discrete energies $\varepsilon_j$, summation by parts gives the passive energy $E_{\rm pas}=\varepsilon_1+\sum_r(\varepsilon_{r+1}-\varepsilon_r)T_r$ when convergent. A single gap after level one or six gives opposite orderings. Ergotropy $\Tr(\rho_O H)-E_{\rm pas}$ also depends on the mean energy.

Consider a common optical recovery system with one mode at $\omega_0=\omega_{\rm c}-\kappa>0$ and a continuum from $\omega_0+\kappa$. At fixed $N$ the ground state is unique and infinitely many states approach the next threshold. The passive infimum is then $N\hbar\omega_0+\hbar\kappa(1-p_1)$. For Sec.~\ref{sm:three-photons-in-one-pulse} the estimated work gain at nominal settings is $[1.49,1.65]\times10^{-5}\hbar\kappa$, assuming lossless transfer including conversion work. Only this work estimate requires the specified receiver.

\Ssection{Optical calibration and unobserved records}\label{sm:optical-calibration-and-unobserved-records}
\Ssubsection{Real probes and complex readout}\label{sm:real-probes-and-complex-readout}

For $f$ use the phase waveform $H$ of Appendix~\ref{app:opt} or the carrier waveform $H_p$ of Sec.~\ref{sm:heat-and-the-centered-two-mode-matrix}. Probe each with $v_1=\Re f$ and $v_2=-\Im f$. Recording both quadratures gives $R(f,\bar f)=R(f,v_1)+iR(f,v_2)$ and $R(f,f)=R(f,v_1)-iR(f,v_2)$ for $R=R_\kappa$ or $R_\delta$. The latter identity determines $X_p=\mathbb E(C_{H_p}^2+C_{H_p^2})-2R_\kappa(H_p,H_p)$ and hence the off-diagonal of $G$ from the same data.

\Ssubsection{Systematic error of the derivative}\label{sm:systematic-error-of-the-derivative}

Let \(h\) be the amplitude of the real probe \(v\), denoted by \(\epsilon\) in Appendix~\ref{app:opt}. With \(\mathbb E_h\) denoting the average for probe amplitude \(h\), let \(Y(h)=\mathbb E_h C_f\). For \(h>0\) and \(|f|,|v|\le1\), set \(D(h)=(Y(h)-Y(-h))/(2h)\). Extrapolating to zero in \(h^2\) gives
\[
 \widehat R_1=D(h),\qquad
 \widehat R_2=\frac{4D(h)-D(2h)}3,\qquad
 \widehat R_3=\frac{64D(h)-20D(2h)+D(4h)}{45}.
\]
Continue the ket to \(z=u+iw\) and use the adjoint of the ket at \(\bar z\) for the bra. At finite time, bounded \(F\le N\) and at most \(N\) optical jumps give analyticity with the square root branch fixed at zero. For rate control the two no-count drifts are physical with rate \(1+uv\) and shifts \(\pm wvF/2\). The jump product needs a correction of modulus \(|1+zv|/(1+uv)\le(1-\rho^2)^{-1/2}\) on \(|z|\le\rho<1\). For detuning control the shift is \(-uvF\), the rates \(1\pm2wv\), and the correction is \((1-4w^2v^2)^{-1/2}\) for \(\rho<1/2\).

Cauchy--Schwarz over physical records and \(|C_f|\le N\) give \(|Y(z)|\le M=N(1-\beta^2\rho^2)^{-N/2}\), with \(\beta=1,2\) for rate and detuning respectively. The bound survives waveform averaging and pulse completion by local boundedness and convergence on the real axis. For \(k=1,2,3\) and \(2^{k-1}h<\rho\),
\begin{equation}
 |\widehat R_k-Y'(0)|\le\frac{M}{\rho}
 \prod_{j=0}^{k-1}\frac{4^jh^2}{\rho^2-4^jh^2}.
 \label{eq:probe-bias}
\end{equation}
Indeed the coefficient of \(z^{2l+1}\) is bounded by \(M/\rho^{2l+1}\). The extrapolation weights cancel \(1\le l<k\). For \(l\ge k\) their sum weighted by \(4^{jl}\) has sign \((-1)^{k-1}\), so summing the geometric series gives the product.

Let $\epsilon_\kappa$ and $\epsilon_\delta$ bound the leakage and detuning slope errors, respectively. Together they contribute at most $\omega(4\epsilon_\kappa+2\Theta\epsilon_\delta)$ to the error in $q$. At the settings below, $h=0.002$, $k=3$, $\rho=0.8/\beta$ bound the exact-mean biases in $q$, in each of $m$ and $p$, and in $X_p$ by $1.43\times10^{-9}$, $6.82\times10^{-16}$ and $1.09\times10^{-12}$, respectively. An error $\sigma$ per modulated mean adds at most $33\sigma/(20h)=825\sigma$ per slope, excluding count and calibration errors.

\Ssubsection{Numerical comparison with force insertions}\label{sm:numerical-comparison-with-force-insertions}

For an auxiliary variable $u$ and $N\le3$, $\mathbb E\sum_j f(t_j)\prod_{i<j}(1+u v(t_i))$ is at most quadratic in $u$. Its centered derivative at $u=0$ gives ordered pairs exactly for $v=f,\bar f$. Fourier recursion for the modulated means uses shifts $\gamma_m k^2+ik\omega$ for phase diffusion or $l\gamma_m+ik\omega$ for carrier power $l$. Each insertion shifts harmonic $k$ by $\pm1$ and increments the carrier power. Thermal moments through degree six and recursion depth seven retain the seventh-order slope term.

In Sec.~\ref{sm:six-photons-at-the-same-apparatus-setting} we tested $N=2,3$ at the lower corner in detuning and decay. In Sec.~\ref{sm:three-photons-in-one-pulse} ($N=3$) we tested the reference and the lower bracket endpoint. For $\widehat R_2,\widehat R_3$ all 80 comparisons fell within the direct force bounds for $q,m,p,e$ at the nodes and four real components and two eigenvalues of $G$ over the boxes. This checks reconstruction using computed ensemble means and a common generator, excluding sampling errors.

\Ssubsection{Entropy bounds from a single optical control}\label{sm:what-can-be-inferred-with-only-one-control}

Counts and leakage modulation fix $U,U_p,|\mu_p|^2$. Intersect $|A_p|\le U_p-|\mu_p|^2$ and $|A-A_p|\le U-U_p$ with $A=(q/\omega-U)/\Theta$ for known heat. These constraints apply to each pulse. For the six-photon comparison the matched heat is the train total $3q_2=2q_3$. For equal but unknown heat we partitioned the common interval $-32\le q\le32$ allowed by $|A|\le U$ into 128 closed intervals, excluding only incompatible ones. In Sec.~\ref{sm:spectral-bounds-on-the-entropy-of-all-emitted-light} set $\ell=0$, bounding carrier entropy by $2\phi((p-e)/2)$ and residual occupation by $g^2(\Theta+1)(U-U_p)$.

The three-photon entropy reduction exceeds 30.07\% without heat data and 44.39\% given equality. For six photons the test is inconclusive without heat data but gives over 8.31\% given equality and 11.56\% given zero heat. The match must be established separately.

\Ssubsection{An undetected record of the first emission}\label{sm:an-undetected-record-of-the-first-emission}
At dephasing rate $\lambda$, the jump $\sqrt{\lambda}\,\mathbf1_{\mathcal N=3}$ acts only before the first emission for three atoms and never for two. Tracing out this field multiplies coherence between first-emission times $t,u$ by $e^{-\lambda|t-u|/2}$. Both controls preserve excitation number between jumps, so counts, their responses and heat stay fixed even as optical entropy can increase. For an initially pure independent record $E$, the spectral argument applies to $OE$. Mixed records also require their initial entropy and correlations.

\Needspace{6\baselineskip}
\Ssubsection{Two-copy purity measurement for few atoms}\label{sm:two-copy-purity-measurement-for-few-atoms}
Let $C$ denote escape of all $N$ photons through the cavity, with probability $r_C(g)$ and conditional optical state $\rho_C(g)$. Interfere two identical independent pulses on a balanced beam splitter, matching all spatial, temporal and polarization modes~\cite{Griffet,Hendrych}. Swapping inputs reverses only the difference mode, so its photon parity measures the swap. Accept exactly $2N$ detected photons across both ports. With number resolution, uniform independent efficiency $\eta$ and no background or extra photons, let $A_{\rm pair}$ denote the acceptance probability and $p_C$ the conditional probability of odd parity in the difference mode. Define $c_C$ by the weak-coupling limit
\[
 A_{\rm pair}(g)=r_C(g)^2\eta^{2N},\qquad
 p_C(g)=\tfrac12(1-\Tr\rho_C(g)^2),\qquad
 \lim_{g\to0}p_C(g)/g^2=c_C .
\]
For $r_C(0)>0$, project the uncentered branches of Sec.~\ref{sm:the-energy-and-entropy-traces} onto $C$, divide by $\sqrt{r_C(0)}$ and remove the component parallel to the selected ket at $g=0$. Their remaining squared norms sum to the selected entropy coefficient $c_C$. Selection preserves the $O(g^4)$ probability of multiple auxiliary quanta, so Sec.~\ref{sm:continuum-entropy-at-weak-coupling} gives the purity limit. The removed weight generally differs from $\Theta D_0$.

\begin{figure}[!htbp]
\centering\includegraphics[hiresbb,width=.9\linewidth]{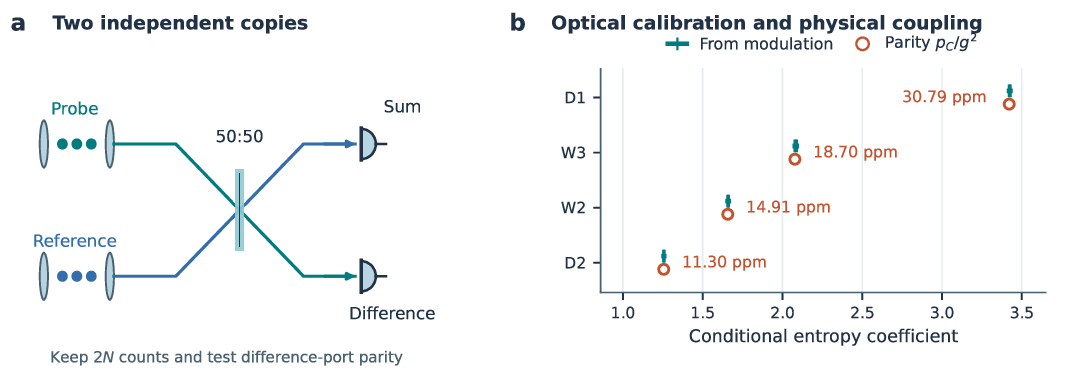}
\caption{Two-copy interference for measuring the purity of the cavity output.
(a) When all $2N$ photons are detected, parity at the difference port measures purity.
(b) Teal intervals bound the weak-coupling limit $c_C$ of $p_C/g^2$. Open circles show $p_C/g^2$ at $g=0.003$, offset vertically for clarity. Labels give the odd-parity probability $p_C$ in parts per million. W2 and W3 denote two- and three-atom pulses (Sec.~\ref{sm:six-photons-at-the-same-apparatus-setting}). D1 and D2 denote positive and negative detuning (Sec.~\ref{sm:three-photons-in-one-pulse}). All settings are nominal.}
\label{fig:purity}
\end{figure}

\noindent\textbf{Optical calibration.}
At $g=0$ apply the joint modulation of Appendix~\ref{app:opt} to one input. Use the shift $-uF\cos\phi$ and leakage rate $\lambda(t)=1+2\sigma u\sin\phi(t)$ with $\Pr(\sigma=\pm1)=(1\pm1/\Theta)/2$, Gaussian phase increments and $\gamma_m=10^{-4}$. Attenuate its amplitude by $\sqrt{(1-2u)/\lambda(t)}$ and compensate any phase shift. Each cavity jump amplitude acquires the same factor $\sqrt{1-2u}$. For $0<u<1/4$ let $P_u$ be the probability of acceptance and odd parity per attempted pair. Using the unmodulated $A_{\rm pair}(0)$ gives
\[
 F_C(u)=\frac{2\Theta P_u}{A_{\rm pair}(0)(1-2u)^Nu^2},\qquad
 \frac{4F_C(u)-F_C(2u)}3\le c_C\le F_C(u).
\]
The pure reference selects the orthogonal component. Phase averaging leaves a series of squared norms in $u^2$ starting at $c_C$ (Sec.~\ref{sm:two-controls-at-finite-modulation}). Compare with the small-$g$ trend without controls. An odd baseline at $g=0$ can signal background, mode mismatch or another record.

For Fig.~\ref{fig:purity} we retained fluorescence in the no-jump loss, propagated cavity jumps and exchanged optical bra indices between copies with independent thermal fields. Comparing orders six and eight in $g$ and expanding the calibration to order 20 at $u=0.10,0.20$ provides a numerical check only. For W2 at $\eta=0.8$, acceptance is 32.5\%. With $p_C=14.91$ parts per million, 21 million attempted pairs give 10\% relative binomial error, comparable to a background of 1.5 parts per million. At 6,000 atoms $\eta^{2N}<10^{-1162}$.

The purified receiver state contains the selected state with weight $r_C$. Convexity and purity bound its largest eigenvalue by $1-y$, where $y=r_C(1-\sqrt{1-2p_C})$. Hence $S(O)\ge h_2(\min\{1/2,y\})$ for binary entropy $h_2$ in nats, giving $c\ge r_C(0)c_C$. The bound captures 86\% of $c$ for W2. For D1 and D2, $(c_C,c)$ equals $(3.42,3.14)$ and $(1.26,1.40)$, respectively. Selected purity alone cannot order full entropies or establish equal heat. For the three-atom pulse W3 of Fig.~\ref{fig:purity} at fixed $g$, let $p_{\rm odd}(\lambda)$ be the conditional odd probability at dephasing rate $\lambda$, so $p_{\rm odd}(0)=p_C(g)$. For two independent first arrivals $t,u$ in $C$, set $D_t=|t-u|$. The dephasing in Sec.~\ref{sm:an-undetected-record-of-the-first-emission} multiplies the squared kernel by $e^{-\lambda D_t}$. Bounding the original squared kernel by the product of its diagonals gives, for a time cutoff $L>0$,
\[
 e^{-\lambda L}p_{\rm odd}(0)+\tfrac12\mathbb E(1-e^{-\lambda\min(D_t,L)})
 \le p_{\rm odd}(\lambda)\le p_{\rm odd}(0)+\tfrac{\lambda}2\mathbb E D_t .
\]
For $g=0.003$ and $L=7$, the conditional odd probabilities satisfy $10^5p_{\rm odd}(0)\le1.87049$ and $10^5p_{\rm odd}(6.5\times10^{-6})\ge2.13478$. In $7.5\times10^7$ independent accepted pairs, assign the higher rate for at least 1,502 odd events and the lower rate for at most 1,501. The one-sided Bernstein bounds on the false-positive and false-negative probabilities are $3.27\%$ and $4.67\%$, respectively (rounded up). This requires about 389 million attempted pairs at $\eta=0.8$. Adding 0.10 parts per million to the baseline odd probability raises the first bound to $5.43\%$.

\Ssection{Collective emission and energy balance}\label{sm:collective-emission-and-energy-balance}

\Ssubsection{Propagating a force insertion}\label{sm:propagating-a-force-insertion}
After $\ell$ emissions ($0\le\ell<N$) we resolve $N-\ell$ excitations in a Gelfand--Tsetlin basis~\cite{bastin}. Let $\mathcal L_\ell$ be the generator between emissions and $\mathcal A_{\ell,s}=s-\mathcal L_\ell$. Write $X_\ell$, $Y_{S,\ell}$ and $Y_{\chi,\ell}$ for the time integrals of the sector state, the symmetrized response and the commutator response, respectively. The sector inputs $(I_\ell,I_{S,\ell},I_{\chi,\ell})$ start at $(\rho_0,0,0)$, where $\rho_0$ is the initial optical state. The integrated equations are
\begin{align}
 \mathcal A_{\ell,0}X_\ell &= I_\ell,\qquad
 \mathcal A_{\ell,s}Y_{S,\ell}=I_{S,\ell}+\{F,X_\ell\}/2,\\
 \mathcal A_{\ell,s}Y_{\chi,\ell}&=I_{\chi,\ell}+i[F,X_\ell].
\end{align}
The summed jump map $\mathcal J_\ell$ takes each solution to the next input. Then $U_0=2\Re\sum_\ell\Tr(FY_{S,\ell})$ and $A_0=\Im\sum_\ell\Tr(FY_{\chi,\ell})$.

To group contributions by insertion time $v$ (Fig.~\ref{fig:2}), propagate $F$ backwards with the trace dual of the uncoupled optical evolution $\mathcal U_o$, including jumps. The superscript $\sharp$ denotes the dual under the trace pairing. This gives
\begin{equation}
 \Phi_s(v)=\int_v^\infty e^{-s(t-v)}\mathcal U_o(t,v)^\sharp F\,dt,\quad
 q_{J,\chi}=-\Theta\Re\int_0^\infty s\Tr\big(\Phi_s(v)i[F,X(v)]\big)\,dv .
\end{equation}
For the commutator contribution to bare heat, replace $s$ outside the trace by $i\omega$. Subtracting the no-jump continuation isolates transport. We retained partial bins among 22,062 sectors (A--D). The 12 paired 3,000-atom histories in Sec.~\ref{sec:dyn} compare $q_J=q_B-w_c$ at 5 and 20~kHz, including the mean force and interaction loss. Table~\ref{tab:1} reports $q_B$ at 20~kHz from the compressed sector sums in Fig.~\ref{fig:3}.

\begin{figure}[!htbp]
\centering\includegraphics[hiresbb,width=.9\linewidth]{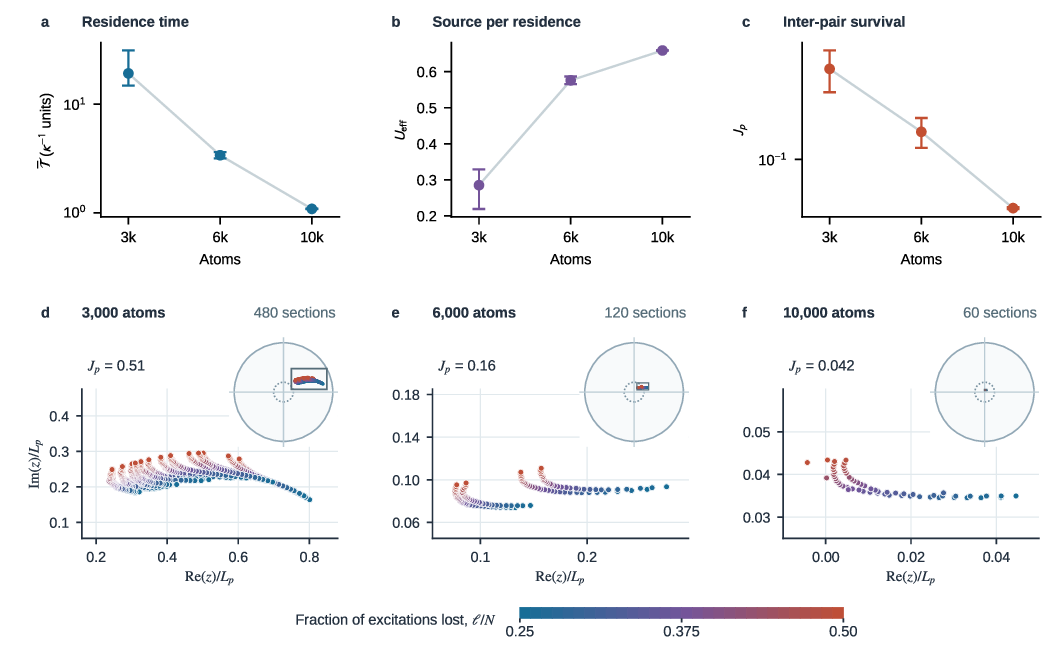}
\caption{Partial cancellation of contributions from pairs of optical states at 20~kHz.
(a)--(c) The panels show mean residence time $\mathcal T$ in units of $\kappa^{-1}$, source strength per unit time $U_{\rm eff}$, and the fraction $J_p$ remaining after cancellation. Bars span the range across histories. Lines guide the eye.
(d)--(f) Each point gives $z/L_p=z_\ell/L_{p,\ell}$ for one interval, colored by $\ell/N$. Insets show the unit disk, the circle of radius 0.2 and the enlarged regions. The fractions remaining (51\%, 16\% and 4.2\%) depend on the basis. Two histories at $N=10{,}000$ cannot establish a scaling law.}
\label{fig:pairs}
\end{figure}

\Ssubsection{Cancellation among optical state pairs}\label{sm:cancellation-among-optical-state-pairs}
Figures~\ref{fig:2} and~\ref{fig:pairs} retain up to three atoms in level~3 and six cavity photons. For the latter we sample $\ell=\lfloor Nk/120\rfloor$, $k=30,\ldots,59$, in 16, 4 and 2 histories. Let $m_\ell=\Tr I_\ell$ and $S_1$ be the part of $i[F,X_\ell]$ with photon-number difference one. Use the Frobenius norm $\|\cdot\|_{\rm F}$. With $R_\ell=(\mathcal A_{\ell,s}^{-1})^\sharp F$, set $b_{ij}=(R_\ell)_{ji}(S_1)_{ij}/m_\ell$, $z_\ell=\sum_{ij}b_{ij}$ and $L_{p,\ell}=\sum_{i<j}|b_{ij}+b_{ji}|>0$. Pooling intervals across histories gives the residence times $\mathcal T_\ell$, the source strength per unit time $U_{\rm eff}$, and the surviving fraction $J_p$,
\[
 \mathcal T_\ell=\Tr X_\ell/m_\ell,\qquad
 U_{\rm eff}=\frac{\sum_\ell\|S_1\|_{\rm F}/m_\ell}{\sum_\ell\mathcal T_\ell},\qquad
 J_p=\frac{\sum_\ell|z_\ell|}{\sum_\ell L_{p,\ell}} .
\]

\Ssubsection{Energy shifts and control work}\label{sm:energy-shifts-and-control-work}
Let $\mathcal D_m$ be the sum of the two mechanical dissipators and $\mathcal H_{\rm int}=-gF(b+b^\dagger)$. Since $\mathcal D_m^\dagger\mathcal H_{\rm int}=-\gamma_m\mathcal H_{\rm int}$, contact work is $w_c=2\gamma_m\Re Z$ with $Z=\sum_\ell\Tr\big(F(iY_{S,\ell}+\Theta Y_{\chi,\ell}/2)\big)$. The coefficients $e_c$ and $e_f$ describe the leading changes in cavity and fluorescence energies from $g=0$, in units of $\hbar\kappa g^2$. The last term of the cavity moment $G_{31}\Re\langle d^\dagger E_{13}\rangle-g\langle F(b+b^\dagger)\rangle$ contributes $-2\Re Z$ to $e_c$ (Sec.~\ref{sm:optical-moments-and-control-work}). Individual fluorescence moments sum to $e_f$.

\begin{center}\begin{minipage}{\linewidth}\centering\small
\Stablecaption{Energy balance in the projected model for three ensemble sizes. The columns Same and Earlier separate the contributions to $\qo$ from the current and preceding emission intervals. Energies are in units of $\hbar\kappa g^2$. We evaluate $\epsilon=e_c+e_f+\qo-w_c$ before rounding.}\label{tab:1}
\begin{tabular}{@{}rrrrrrrr@{}}
\toprule
$N$&Same&Earlier&$\qo$&$e_c$&$e_f$&$w_c$&$10^8\epsilon$\\\midrule
3,000&54.34&$-29.98$&24.37&$-26.02$&1.93&0.276&5.98\\
6,000&69.33&147.52&216.85&$-227.13$&12.05&1.77&7.58\\
10,000&80.27&1,046.71&1,126.98&$-1,185.28$&64.98&6.69&5.58\\
\bottomrule
\end{tabular}
\end{minipage}\end{center}

For Fig.~\ref{fig:3} we diagonalized the driven atomic subspace, capped upper-state and photon occupations at $(6,6),(5,5),(5,5)$ and normalized projected inputs. We omitted weak branches or sampled weighted subsets. For eligible Young diagrams grouped by third-row length $0,1,{\geq}2$, elimination along moment-matrix null vectors retained 43, 11 and 8 representatives, preserving selected energy moments to rounding accuracy. Discarded branches may alter later responses. The original seed and some thresholds are unavailable.

We sum through 2,887, 5,784 and 9,752 losses, including subsequent fluorescence. Integrated currents give $N-W_L/(\hbar\omega_L)$ of $3\times10^{-5}$, 0.444 and 3.96. Exact endpoint subtraction avoids amplifying these errors by the carrier energy.

\Ssection{Comparing pulse trains}\label{sm:comparing-pulse-trains}
\Ssubsection{Sampling and heat matching}\label{sm:sampling-and-heat-matching}
With choice probabilities $p_j$, the entropy in Eq.~\eqref{cost} averaged over trains is $S(O|R)=\sum_j p_j S(\rho_{O|j})$. Discarding $R$ can add $I(O{:}R)>0$ even at $g=0$. We exclude costs of recording and erasure.

For any additive $X$, $\delta X=5X_6-10(1-r)X_3-3rX_{10}$ (sizes in thousands). Per size, the same eight histories are used at high $(6,12)$ and low $(3,6)$ cutoffs on excited atoms and cavity photons, respectively. Another 48 use the latter. For $D_0$, pair mean-intensity Fourier amplitudes from distinct histories. Add the unit-weight 20 kHz peak to a trapezoidal integral over $0$--$12$~kHz in 0.1 kHz steps with weight $\sum_\pm 0.005/\{\pi((f\pm20)^2+0.005^2)\}$ ($f$ in kHz).

\begin{center}\begin{minipage}{\linewidth}\centering\small
\Stablecaption{Force-derivative estimates of the heat and entropy coefficients at 1~mK. Values in each triplet correspond to 3,000, 6,000 and 10,000 atoms, respectively. The last column gives the central 95\% range of the reduction in $c$ at equal heat.}\label{tab:2}
\setlength{\tabcolsep}{4pt}
\begin{tabular}{@{}lrrr@{}}
\toprule
Sample & $\qo$ & $10^{-6}c$ & 95\% range\\\midrule
8, high & 25.90, 219.28, 1134.41 & 16.98, 40.84, 72.70 & 6.4--14.8\%\\
8, low & 25.90, 219.25, 1071.07 & 16.97, 40.85, 71.55 & 7.0--14.4\%\\
48, low & 23.97, 216.33, 1133.82 & 16.16, 40.73, 72.91 & 11.1--15.4\%\\
\bottomrule
\end{tabular}
\end{minipage}\end{center}

\Ssubsection{Sensitivity of heat matching to the optical response}\label{sm:how-the-response-determines-the-heat-match}
At equal heat $\delta A_0=-\delta U_0/\Theta$, so $\delta c=(\Theta-\Theta^{-1})\delta U_0-\Theta\delta D_0$. For the three samples in Table~\ref{tab:2}, the first term contributes 10.72, 10.75 and 13.07 percentage points, respectively, to the force-derivative reductions in Table~\ref{tab:3}.

\noindent\textbf{Direct propagation.}
Retain all modes within each cutoff. With $Y_\ell=Y_{\chi,\ell}$, $D_F=\mathcal L_o^\dagger F$, sector force $F_\ell$ and bars denoting sample means,
\[
 A_0^{\rm force}=\Im\frac{\sum_\ell\Tr(D_F\overline{Y_\ell})}{s},\qquad
 A_0^{\rm trace}=\Im\sum_\ell\Tr(F_\ell\overline{Y_\ell}).
\]
Let $\mathcal J_{\ell,b}$ be the jump map into child Young diagram $b$. Choose among the $K$ children with probabilities $p_b=(1-\epsilon)w_b/\sum_jw_j+\epsilon/K$, $\epsilon=10^{-8}$. Here $w_b$ sums outgoing masses $\Tr(\mathcal J_{\ell,b}X_\ell)$ over both cutoffs or the low cutoff alone. Propagate state and response with $\widehat{\mathcal J}_\ell=\mathcal J_{\ell,b}/p_b$ without renormalizing. Since $\Tr(F_\ell i[F_\ell,X_\ell])=0$, summing the equations in Sec.~\ref{sm:propagating-a-force-insertion} until the force vanishes gives
\[
 \sum_\ell\Tr\big((D_F-sF_\ell)Y_\ell\big)
 =\sum_\ell\Tr\big(F_{\ell+1}(\mathcal J_\ell-\widehat{\mathcal J}_\ell)Y_\ell\big).
\]
With exact weights and full branch support, each right-hand term has zero conditional mean, implying equal expectations.

\noindent\textbf{Projected propagation.}
All three fits use projected $U_0$ and $D_0$. Only the projected trace fit also uses a projected $A_0$. For the complex symmetric generator let the columns of $R$ be the right eigenvectors approaching zero upper excitation as couplings vanish. At jumps and insertions project each matrix $B$ by $\mathcal P B=\Pi B\Pi^\dagger$, $\Pi=R(R^{\rm T}R)^{-1}R^{\rm T}$. Propagate projected solutions (tildes) with the map $\alpha T$, where $T=\mathcal P_{\ell+1}\mathcal J_{\ell,b}$ and $\alpha$ normalizes the input. At low cutoff $\alpha=1/\Tr(T\widetilde X_\ell)$. At high cutoff match the separately propagated cavity flux $h_{\ell+1}$,
\[
 X^*_{\ell+1}=\mathcal A_{\ell+1,0}^{-1}T\widetilde X_\ell/p_b,\qquad
 \alpha=\frac{h_{\ell+1}}{p_b\Tr(F_{\ell+1}X^*_{\ell+1})}.
\]
Initialize with projected density and $p_b=1$. In the direct-propagation identity for $\sum_\ell\Tr\big((D_F-sF_\ell)Y_\ell\big)$, use the projected solutions, replace $\widehat{\mathcal J}_\ell$ by $\alpha T$ and subtract $\sum_\ell\Tr\big(F_\ell\mathcal P_\ell(i[F_\ell,\widetilde X_\ell])\big)$ on the right. Neither residual necessarily averages to zero.

\Ssubsection{Paired comparison of estimators}\label{sm:paired-comparison-of-estimators}
We resampled whole histories with replacement 32,768 times, independently across sizes and jointly across estimators. Each draw recomputed $D_0$ from pairs, used the same $A_0$ for heat and entropy and refitted $r$ without clipping. Central 95\% ranges measure sampling variation only.

\begin{center}\begin{minipage}{\linewidth}\centering\small
\Stablecaption{Reduction in $c$ at equal heat by response estimator. The last two columns give the percentages of all resamples with no feasible match or a higher $c$ after matching, respectively.}\label{tab:3}
\setlength{\tabcolsep}{4pt}
\begin{tabular}{@{}llrrrrrr@{}}
\toprule
Sample&Response&$r$&$5q_{B,6}$&Reduction&Mean force (percentage points)&No match&$\delta c<0$\\\midrule
8, high &Force derivative&0.266&1,096&10.57\%&$-0.16$&0\%&0\%\\
&Trace &0.072&235&15.16\%&$-0.83$&52.7\%&4.1\%\\
&Projected trace &0.067&211&15.29\%&$-0.85$&53.7\%&4.2\%\\\addlinespace
8, low &Force derivative &0.283&1,096&10.65\%&$-0.10$&0\%&0\%\\
&Trace &0.075&233&15.23\%&$-0.83$&52.9\%&3.1\%\\
&Projected trace &0.070&211&15.34\%&$-0.84$&53.8\%&3.0\%\\\addlinespace
48, low&Force derivative &0.266&1,082&13.18\%&$+0.11$&0\%&0\%\\
&Trace &0.596&1,410&3.95\%&$+1.53$&24.2\%&13.5\%\\
&Projected trace &0.621&1,388&3.24\%&$+1.64$&26.7\%&13.9\%\\
\bottomrule
\end{tabular}
\end{minipage}\end{center}

For 48 histories the direct trace gave heat standard deviations 15.6, 22.4 and 12.7 times those of the force derivative. The derivative fit gave a central 95\% range of $0.247$--$0.287$ for $r$. The sector sum yields $r=0.268$ and a mismatch of 5.20 (0.48\%) at the force fit. Systematic errors may be shared.

For the two trace estimators in Table~\ref{tab:3}, holding $r$ at the force fit within each draw gives heat mismatches $\delta q_B$ of 772 ($-257$ to 1,798) and 785 ($-245$ to 1,813) for the direct and projected trace estimates, respectively. Pairing isolates a shift of 13.4 (11.2--15.8) from projection and renormalization.

\Ssubsection{Cavity counts and optical entropy at fixed total photon number}\label{sm:what-changes-at-fixed-total-photon-number}
The mean cavity count $n_c$ comes from the zero-frequency intensity amplitude. For the two eight-history samples, $n_c$ falls by 10.98\% and 10.61\% at the Fig.~\ref{fig:4} matches. The corresponding reductions in $c/n_c$ are $-0.47$\% (central 95\%, $-3.02$ to $2.02$\%) and $0.05$\% ($-1.42$ to $1.52$\%). Both ranges include zero, as in the 48-history sample. The sector sum gives a 12.17\% fall in $n_c$ at its own match. For 48 histories the summed $(d_+,d_-)$ in units of $10^6$ are $(102.13,101.54)$ and $(88.71,88.11)$ for reference and alternative. The latter pair differs by 0.336\% of its sum.

For eight low-cutoff histories, retaining all modes within the cutoff shifts $U_0$ by $-0.00057$, $+0.0127$ and $-0.529$ percent. Refitting at fixed $A_0,D_0$ gives 10.83\%. Let $m_i$ be the number of pulses in a train with a single atom number per pulse, with $(m_3,m_6,m_{10})=(10,5,3)$, and let $(x_i,y_i)=m_i(q_{B,i},c_i)$. Eliminating $r$ gives
\[
 \frac{\delta c}{5c_6}=
 \frac{(y_6-y_3)(x_{10}-x_3)-(x_6-x_3)(y_{10}-y_3)}
 {y_6(x_{10}-x_3)} .
\]
Varying the nine $U_0,A_0,D_0$ independently by $\pm5\%$ gives $x_3<x_6<x_{10}$ and $y_6>0$ at all 512 corners. Cancellation of $x_3y_3$ makes the ratio monotone or constant in each input. Under this unverified assumption the minima are 0.22, 0.32 and 3.00 percent in the sample order of Table~\ref{tab:2}. Raising both outer $U_0$ by 8\% and lowering the middle one by 8\% gives $-1.85$\% for 48 histories.

\Needspace{9\baselineskip}\Ssection{Thermal and optical tests}\label{sm:thermal-and-optical-tests}
\Ssubsection{Cooling with an imperfect heat match}\label{sm:cooling-with-an-imperfect-heat-match}
For $T_1>T_2>0$ let $\delta_i=\delta q_B(T_i)$ and $\Theta_i=\Theta(T_i)$. At fixed $r$, subtracting the two-temperature relations for the two trains gives
\begin{equation}
 \delta c(T_1)=\frac{(\Theta_1^2-1)\,\delta_2-(\Theta_1\Theta_2-1)\,\delta_1}
 {\omega(\Theta_1-\Theta_2)}-\Theta_1\,\delta D_0 .
 \label{eq:unmatched}
\end{equation}
At fixed $\delta_2,\delta D_0$, positive $\delta_1$ lowers the inferred contrast. At fixed calibration, sum the absolute input errors weighted by the absolute coefficients to bound the error in $\delta c$. Nearby temperatures amplify it. Ending calorimetry at $\tau_w$ after the force stops at $\tau_f$ misses $E_m(\tau_f)e^{-2\gamma_m(\tau_w-\tau_f)}$. Check pump heating at matched illumination with Raman emission suppressed and bound backaction by varying thermometer strength.

\begin{center}\begin{minipage}{\linewidth}\centering\small
\Stablecaption{Heat coefficients at 0.1~mK for pulse trains matched at 1~mK. The drop is relative to the reference at 0.1~mK. Each paired resample refits $r$ at 1~mK. Dashes indicate unavailable 95\% ranges.}\label{tab:4}
\setlength{\tabcolsep}{4pt}
\begin{tabular}{@{}lrrrrrr@{}}
\toprule
Sample and response & $r$ & \multicolumn{2}{c}{0.1 mK heat coefficients} & $\delta_2$ & Drop & 95\% range\\
 & & Reference & Alternative & & & for $\delta_2$\\\midrule
8 high, derivative &0.266&272.05&254.86&17.20&6.32\%&10.21--24.39\\
8 low, derivative &0.283&272.06&254.81&17.25&6.34\%&11.15--23.64\\
48 low, derivative &0.266&270.03&249.12&20.90&7.74\%&17.36--24.61\\
48 low, trace &0.596&302.89&299.03&3.87&1.28\%&---\\
48 low, projected trace &0.621&300.63&298.07&2.56&0.85\%&---\\
Sector sum &0.268&270.23&249.04&21.19&7.84\%&---\\
\bottomrule
\end{tabular}
\end{minipage}\end{center}

At a match, $\delta_2=\omega(1-\Theta_2/\Theta_1)\delta U_0$. The 48-history fits share $U_0$ at each size but change $r$ and hence $\delta U_0$. The derivative fit with $\delta D_0\simeq-111$ recovers the contrast in Fig.~\ref{fig:4} (Tables~\ref{tab:2} and \ref{tab:3}). The calculation uses unrounded probabilities and coefficients throughout. The sector sum uses Table~\ref{tab:5} and may share systematic errors.

\Ssubsection{Uncertainty and source stability}\label{sm:uncertainty-and-source-stability}
Minimize Eq.~\eqref{eq:unmatched} over joint measurement and calibration uncertainties, requiring heat bracketing and a matching denominator $3q_{B,10}(T_1)-10q_{B,3}(T_1)$ bounded away from zero. For independent uncertainty in $r$, linearity at fixed remaining inputs reduces the test to both endpoints. A positive minimum establishes the ordering.

For the 48-history derivative fit, changing $r$ by 0.01 shifts $\delta_1$ by 31.6 and the fractional reduction by 0.28 percentage points in magnitude. The reduction vanishes near $r=0.736$, distinct from the sufficient threshold in Fig.~\ref{fig:5}(c). Applying the 48-history fit retrospectively to eight histories gives relative heat differences of 0.011\% and 4.61\% at 1 mK (high and low cutoffs) and 6.33\% and 8.46\% at 0.1 mK, using the respective reference heats.

At fixed $r$, define the interpolation weight $a_T=(\Theta_1-\Theta_3)/(\Theta_1-\Theta_2)$ for a third temperature $T_3$. Then $\delta_3=(1-a_T)\delta_1+a_T\delta_2$. The same linear relation holds for either train separately. Agreement cannot exclude drift or hidden records. Drift $\varepsilon$ in $\delta A_0$ alone shifts $\delta_2$ by $\omega\Theta_2\varepsilon$, requiring $|\varepsilon|\lesssim5.5$ for a shift below 10\% of 20.90. At both temperatures check $\delta A_0$ by resonance modulation, $\delta U_0$ by leakage modulation and counts, and $\delta D_0$ by intensity traces.

\Ssubsection{Detuning and temperature}\label{sm:detuning-and-temperature}
For $0<A_0<U_0$ at positive detuning, reversing detuning at fixed two-photon resonance gives $q_B=0$ at $T_*=\hbar\omega_m/\big(2\kb\,\operatorname{artanh}(A_0/U_0)\big)$ (Sec.~\ref{sm:why-passive-counts-do-not-suffice}).

\begin{center}\begin{minipage}{\linewidth}\centering\small
\Stablecaption{Heat coefficients at 1~mK for opposite pump detunings. Reversing the detuning changes the sign of $q_B$ for 6,000 and 10,000 atoms. The projected sector sums give $q_B=0$ at $T_*$ for negative detuning. In $H_c=B_c+n_c$, $B_c$ includes coincident indices.}\label{tab:5}
\begin{tabular}{@{}rrrrrrr@{}}
\toprule
$N$&$U_0$&$A_0$&$q_B(+\Delta)$&$q_B(-\Delta)$&$T_*$ (mK)&$H_c$\\\midrule
3,000&7,868.53&2.655&24.37&4.25&1.422&3,951.60\\
6,000&19,775.53&47.749&216.85&$-144.94$&0.199&10,113.38\\
10,000&35,239.63&280.564&1,126.98&$-998.84$&0.060&19,111.90\\
\bottomrule
\end{tabular}
\end{minipage}\end{center}

\Ssubsection{Bounding the entropy from one leakage response}\label{sm:bounding-the-entropy-from-one-leakage-response}
At $g=0$ put $L=U_0-H_c$ and $x=n_c+L/2$. For each unweighted branch $\sigma=\pm1$, set $v_\sigma=e^{i\sigma\phi}$, $W_\sigma=W_{v_\sigma}$, $C_\sigma=C_{v_\sigma}\psi_0$ and $E_\sigma=W_\sigma-C_\sigma$. Inner products include the waveform average (Secs.~\ref{sm:the-count-term-and-the-two-optical-derivatives}, \ref{sm:heat-and-the-centered-two-mode-matrix} and \ref{sm:the-energy-and-entropy-traces}). The squared norms of $W_\sigma$, $C_\sigma$ and $E_\sigma$ are $U_0+\sigma A_0$, $B_c$ and $n_c$. Thus $P_\perp E_\sigma=E_\sigma$ gives $\Re\langle E_\sigma,P_\perp W_\sigma\rangle=x+\sigma A_0/2$. For $n_c>0$, Cauchy--Schwarz and the triangle inequality applied to $c=\sum_\sigma(\Theta+\sigma)\|P_\perp W_\sigma\|^2/2$ give
\begin{equation}
 2(1-\Theta^{-2})L
 \leq\frac{(1-\Theta^{-2})x^2+(A_0/2+x/\Theta)^2}{n_c}
 \leq\frac{c}{\Theta}
 \leq(\sqrt{B_c}+\sqrt{n_c})^2\leq 2H_c .
\end{equation}
The first inequality uses $(n_c-L/2)^2\geq0$. At $n_c=0$ the force vanishes. For $L_6>0$ and $\Theta>1$,
\begin{equation}
 \frac{\delta c}{5c_6}\geq 1-
 \frac{10(1-r)H_{c,3}+3rH_{c,10}}{5(1-\Theta^{-2})L_6}.
 \label{eq:oneslope}
\end{equation}
With sector inputs this bound is positive below $r_*=(5(1-\Theta^{-2})L_6-10H_{c,3})/(3H_{c,10}-10H_{c,3})\simeq0.494$. Substituting only the trace fits for $r$ raises the required $L_6$ to 10,026 and 10,116. Neither supplies an independent $L_6$. For $0\le r\le0.30$, simultaneous upper bounds of 103\% of both $H_c$ estimates and a lower bound of 97\% of the $L_6$ estimate would guarantee a reduction above 1.39\%. Joint sector uncertainties are unavailable. Equal heat requires independent verification.

\Ssubsection{Leakage modulation with 6,000 atoms}\label{sm:leakage-modulation-with-6000-atoms}
For $v=\cos\phi$, take $\phi=2\pi\nu t_{\rm lab}+\phi_0$ with uniform $\phi_0$ and Cauchy frequency $\nu$ centered at 20 kHz with half-width 5 Hz. Its characteristic function reproduces the two-time kernel in Appendix~\ref{app:opt}. Higher moments can differ.

Multiply the escape rate by $1+\epsilon v$, with $\epsilon=\zeta jh$, $h=0.002$, independent fair sign $\zeta$ and $j=1,2,4$ drawn with probabilities $(256,40,1)/297$. In the following counting tests $Z$ denotes the efficiency-corrected count at fixed $\eta$, $Z=Z_{\rm d}/\eta$, where $Z_{\rm d}$ is the raw weighted count of Fig.~\ref{fig:6}(c). Explicitly,
\[
 Z=-3300\,\zeta\,{\rm sign}(b_j)\sum_{\rm detected}v(t_i)/\eta,\qquad
 (b_1,b_2,b_4)=(64,-20,1).
\]
Keep empty records. For $Y(\epsilon)=\mathbb E_\epsilon C_v$ averaged over waveforms, randomization gives $\mathbb E Z=-4\widehat R_3$ before bandwidth restriction (Sec.~\ref{sm:systematic-error-of-the-derivative}), targeting $L=-4Y'(0)$. For $|\nu|>100$~kHz omit modulation and retain the trial with $Z=0$. With 4,891 cavity photons per pulse and $\eta=0.8$, the sector estimate gives a linearized detected contrast $-\eta hL/2\simeq-7.73$ between $+h$ and $-h$. Check recovery, saturation and efficiency with independent light, calibrate leakage and resonance by decay and spectroscopy, and repeat at fixed coupling.

We allow 250.44 units of systematic error in $L$. Sec.~\ref{sm:systematic-error-of-the-derivative} at radius $\rho=0.034$ bounds finite steps by 64.792. Sec.~\ref{sm:recovering-force-correlations-from-the-cavity-output} bounds missing response by $4N\sqrt N\Pr(|\nu|>100\,{\rm kHz})<61.641$. Relative efficiency $\eta_{\rm act}/\eta=1+\xi\epsilon v$ adds $\xi\epsilon\mathbb E_\epsilon C_{v^2}$ to $Y$, shifting the full-band slope $L$ by $-2\xi n_c$ with finite-step correction at most $64.792\rho|\xi|$. Thus $|\xi|\le0.002$ (16 parts per million at peak modulation) costs less than 24.005. The remaining 100 covers residual coupling, timing, drift and unintended detuning. All allowances require independent checks.

Pair each modulated pulse with two independent unmodulated pulses sharing a fresh waveform. For detected counts $m_i$ and sums $z_i=\sum_{\rm detected}e^{-i\phi(t_j)}$ form
\[
 W_{\rm c}=Z+\frac{(2\eta-1)(m_1+m_2)+|z_1-z_2|^2}{2\eta^2},
 \qquad W_U=W_{\rm c}+\frac{\Re(z_1\bar z_2)}{\eta^2}.
\]
Independent thinning (Sec.~\ref{sm:why-passive-counts-do-not-suffice}) gives means $U_{\rm c}=U_0-D_0$ and $U_0$ up to modulation and calibration errors. Since $|A_0|\le U_{\rm c}$, multiply the lower and upper limits on $U_{\rm c}$ by $1\mp1/\Theta$ to enclose $c/\Theta$. Apply the same factors to $U_0$ for $M_2/\Theta$.

\Ssubsection{Two controls at finite modulation}\label{sm:two-controls-at-finite-modulation}
Let $R_u$ denote the product over detected photons in Eq.~\eqref{jointprod} of Appendix~\ref{app:opt}. Conditional on a full cavity record, independent detection at constant efficiency gives mean $\prod_i\lambda(t_i)^{-1}$, canceling each modified jump probability. Between emissions the ket generator gains $iu e^{i\sigma\phi}F$. The term with $k$ insertions carries $e^{ik\sigma\phi_0}$, so phase averaging leaves squared norms times $u^{2k}$. The constant is one. The single insertion gives $U_0+\sigma A_0$ (Sec.~\ref{sm:recovering-force-correlations-from-the-cavity-output}) and hence $M_2/\Theta$ after averaging $\sigma$. This expansion holds at finite time. For $0<u<a<1/2$, the conditional mean at $a$ is bounded by $(1-2a)^{-N}$, controlling the positive series tail at $u$ uniformly through completion.

Use Sec.~\ref{sm:leakage-modulation-with-6000-atoms} frequencies at $u=0.0002$ and $2u$. For $|\nu|>1$~MHz omit probing and set $R_u=1$ at either amplitude. Since $\|W_{\exp(i\sigma\phi)}\|\le N+\sqrt N$ (Sec.~\ref{sm:the-count-term-and-the-two-optical-derivatives}), the omitted coefficient costs at most $B=(N+\sqrt N)^2\Pr(|\nu|>1\,{\rm MHz})<117.62$. Positivity gives
\[
 \max\{0,(4G(u)-G(2u))/3\}\le M_2/\Theta\le G(u)+B .
\]
The sector estimates for the leading mean product shifts are $7.91\times10^{-4}$ and $3.16\times10^{-3}$. Allowing 100 units of bias per $G$ requires absolute accuracy of 4 and 16 parts per million, respectively.

\Ssubsection{Confidence limits for prospective measurements}\label{sm:confidence-limits-for-prospective-measurements}
For independent observations $Y_i\in[l,b]$ with common mean $l<m<b$, choose a failure probability $0<\alpha<1$, fix $0<\beta<1$ and take $z_i=(Y_i-m)/(m-l)$ for a lower limit or $(m-Y_i)/(b-m)$ for an upper limit~\cite{Waudby}. The non-negative product $\prod_i(1+\beta z_i)$ has mean one. Reject $m$ at the prespecified sample size if the product reaches $1/\alpha$. We bound $\ln(1+\beta z)\ge\beta z-(-\ln(1-\beta)-\beta)z^2$ for $z\ge-1$. For $k>1$ observations we bound the quadratic term using $k^{-1}\sum_i z_i^2\le\bar z^2+s_z^2$, where $\bar z$ is the sample mean and $s_z^2=\sum_i(z_i-\bar z)^2/(k-1)$. Widen limits for systematic errors.

Assume $\eta=0.8$, $|Z|\le3300N/\eta$, mean 9,662.15 and standard deviation 250,000. Both lower limits include a deduction of 250.44 for systematic error. For $\alpha=0.05$ the lower bound at $\beta=0.8$ approaches only 6,857 as sample size grows. At $\beta=0.18$ prespecified for 1.5 million pulses it would reach 8,878, just above the sector threshold in Fig.~\ref{fig:5}(c) with $r$ and both $H_c$ fixed. The actual test requires simultaneous calibration and independent heat matching. For both $W$ statistics use support $[-24{,}750{,}000,137{,}255{,}625]$ and $\beta$ values for the lower and upper limits of $(0.35,0.79)$. Bound $R_u$ and $R_{2u}$ by raising the extreme single-event factors to $N$. Use $(0.04,0.53)$ at $u$ and $(0.02,0.98)$ at $2u$. Splitting failure probability 0.0125 equally between tails for each interval ensures at least 95\% simultaneous coverage despite shared data.

Assume 700,000 triples with means $(19{,}549,19{,}800)$ for $(W_{\rm c},W_U)$ and standard deviations 250,000, plus eight million fresh pulses per amplitude with product means $(1.000792,1.003168)$ and standard deviations $(0.025,0.05)$. Allowing 250.44 per $W$ and 100 per $G$ plus $B$ gives 18,194--21,514 for $c/\Theta$ from $W_{\rm c}$. For $M_2/\Theta$, $W_U$ gives 18,445--21,765 and the product measurements $G(u),G(2u)$ give 18,098--20,937. Disjoint intervals for $M_2/\Theta$ would challenge the model or calibration. Overlap leaves mean heat and hidden records untested.

\Ssubsection{A one-sided test through the modulated port}\label{sm:a-one-sided-test-through-the-modulated-port}
For the 6,000-atom example let the monitored mirror supply fraction $p$ of the baseline linewidth. Change only its contribution by $x=\epsilon v$ in baseline linewidth units. All ports share the same jump up to proportionality. Assume independent detection, no background, stable parameters and all losses retained in the optical state. With linear downstream gain drift $\xi x$, the detection probability per escaping photon relative to baseline $\eta_0$ and the apparent full-band response are
\[
 a(x)=\frac{1+x/p}{1+x}(1+\xi x),\qquad
 L_{\rm app}=L-2n_c\big((1-p)/p+\xi\big).
\]
The port term can only lower the apparent response, so omitting it gives a conservative lower limit on $L$. Monitoring a fixed port while varying another invalidates the test.

For $p\ge1/2$, $0<\eta_0\le0.25$, and $|\xi|\le0.125$, use the contour radius $\rho=0.034$. The bound $|a|\le(1+0.125\rho)(1+\rho/(1-\rho))$ raises the finite-step allowance in Sec.~\ref{sm:leakage-modulation-with-6000-atoms} to 67.36. Uniform initial phase scales the slope shift by the in-band probability. Missing response costs at most 61.65 and adverse gain drift at most $2N|\xi|\le1{,}500$. The 0.1\% gain tolerance applies only to this waveform. Allow a further 500 for waveform errors, phase lag, residual coupling and source changes. Thus the raw score $Z_{\rm d}$, obtained by omitting $1/\eta$ in $Z$, satisfies $\mathbb E Z_{\rm d}\le\eta_0(L+2{,}130)$.

To check the 500 allowance, measure both the leakage and resonance waveforms and their phase lag. In interleaved controls, vary these errors, residual coupling and source parameters over their calibrated ranges. Bound the adverse shifts in $\mathbb E Z_{\rm d}/\eta_0$ jointly, including interactions, within the calibration budget below. Withhold the sign claim if their combined upper bound exceeds 500 or cannot be established.

Use Sec.~\ref{sm:confidence-limits-for-prospective-measurements} with endpoints $\pm19{,}800{,}000$, $\beta=0.68$ and failure probabilities 0.025 each for the lower limit $d$ on $\mathbb E Z_{\rm d}$ and for all calibrations combined. If $d>532.5$, then $L\ge d/0.25-2{,}130>0$. The marked example in Fig.~\ref{fig:6}(c) gives $d=642.64$. Sec.~\ref{sm:bounding-the-entropy-from-one-leakage-response} converts the unrounded limit to $c_6$. The curves supply no stopping rule or estimate of detection power.

For $p=0.92$ and $\xi=0$, use the detected count $C_v^{\rm det}$ of Sec.~\ref{sm:why-passive-counts-do-not-suffice}. Its unmodulated variance is $\operatorname{Var}(C_v^{\rm det})=\eta_0^2[B_c+(\eta_0^{-1}-1)n_c]/2$. At $\eta_0=0.20$ the sector sum gives 978 detections per pulse, linearized raw mean 1,762 and estimated standard deviation 74,000. At 10\% efficiency the latter two fall to 881 and 52,000, requiring about 420,000 pulses at those sample moments. Equal ports give $L_{\rm app}\simeq-120$ even at constant gain.

To calibrate $\xi$, bypass the mirror with equal known fluences at both extrema. For independent Poisson counts $N_\pm^{\rm cal}$ at $x=\pm0.008$ with total $m$, the contrast $(N_+^{\rm cal}-N_-^{\rm cal})/m$ estimates $0.008\xi$. Hoeffding's inequality bounds its error by $\sqrt{2\ln(2/0.0125)/m}$ except with probability 0.0125, half the calibration budget. At 16 million detections, absolute contrast at most 0.0002 suffices. Port rescaling invalidates this binomial argument. Verify linearity and transfer to the burst intensity, bandwidth and waveform.

\Needspace{34\baselineskip}\Ssubsection{A shared detection bias}\label{sm:a-shared-detection-bias}
At fixed downstream gain set $\rho=(1-p)/p$, $x=2\sigma u\sin\phi$ and $\lambda=1+x$. Let $G_{\rm app}(u)$ be the value of Eq.~\eqref{jointprod} computed with the baseline efficiency $\eta_0$. Using that efficiency in $R_u$ despite actual efficiency $\eta_0 a(x)$ gives the conditional factor per escaping photon
\(
 1+a(x)(\lambda^{-1}-1)=\lambda^{-1}(1-\rho x^2/\lambda).
\)
The residual starts at second order, so unmodulated histories suffice. Their event times are independent of $\phi_0$, giving $\langle x^2\rangle=2u^2$ per event. With at most $N$ events, at full bandwidth
\[
 \lim_{u\to0}G_{\rm app}(u)=M_2/\Theta-2\rho n_c,\qquad
 H_c+L_{\rm app}=U_0-2\rho n_c .
\]
Adding $A_0/\Theta$ to the second estimate leaves both biased equally (Fig.~\ref{fig:portbias}).

\begin{figure}[!htbp]
\centering
\includegraphics[hiresbb,width=.9\linewidth]{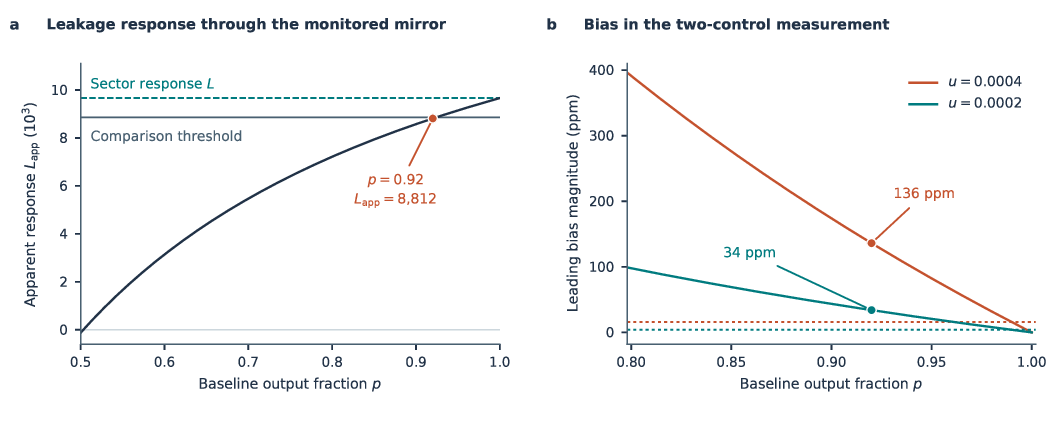}
\caption{Measurement bias due to variations in photon collection efficiency. The estimates use the full frequency range for 6,000 atoms at constant downstream gain (Fig.~\ref{fig:6}(b)).
(a) When the monitored port accounts for $p=0.92$ of the linewidth, the apparent leakage response falls by 851 to 8,812. The bias exceeds the margin of 804 in Fig.~\ref{fig:5}(c), leaving the entropy ordering unresolved.
(b) Curves show the magnitudes of the leading biases in the mean products. At $p=0.92$ (dots), the signed biases are $-34$ and $-136$ parts per million for $u=0.0002$ and $0.0004$. Dotted lines mark the respective allowances of 4 and 16 parts per million.}
\label{fig:portbias}
\end{figure}

For a calibrated profile $\eta(t)$, keep each detection independently with probability $\eta_*/\eta(t)$, $0<\eta_*\le\inf_t\eta(t)$, giving constant efficiency $\eta_*$ in both protocols. Alternatively, using $\eta(t_j)$ in each product factor restores its mean $\lambda^{-1}$. Reassess statistical ranges, calibration uncertainty and linearity in either case.

\end{document}